\documentclass[aps,prb,reprint,superscriptaddress,nofootinbib,longbibliography,floatfix]{revtex4-2}

\usepackage[T1]{fontenc}
\usepackage[utf8]{inputenc}
\usepackage{amsmath,amssymb,amsfonts}
\usepackage{bm}
\usepackage{graphicx}
\usepackage{booktabs}
\usepackage{array}
\usepackage{dcolumn}
\usepackage{hyperref}
\usepackage[dvipsnames]{xcolor}
\definecolor{prxpink}{RGB}{214,72,128}
\hypersetup{
    colorlinks=true,
    linkcolor=prxpink,
    citecolor=prxpink,
    urlcolor=prxpink
}
\AtBeginDocument{%
    \let\OriginalBibinfo\bibinfo
    \renewcommand{\bibinfo}[2]{%
        \begingroup
        \def\BibinfoField{#1}%
        \def\BibinfoTitle{title}%
        \def\BibinfoBooktitle{booktitle}%
        \ifx\BibinfoField\BibinfoTitle
            \textcolor{black}{\OriginalBibinfo{#1}{#2}}%
        \else\ifx\BibinfoField\BibinfoBooktitle
            \textcolor{black}{\OriginalBibinfo{#1}{#2}}%
        \else
            \OriginalBibinfo{#1}{#2}%
        \fi\fi
        \endgroup
    }%
}
\usepackage[normalem]{ulem}
\usepackage{tabularx}
\usepackage{mathrsfs}

\usepackage{makecell}

\newcommand{\SD}[1]{%
  \ifmmode
    \text{\textcolor{ForestGreen}{\textit{SD: #1}}}%
  \else
    \textcolor{ForestGreen}{\textit{SD: #1}}%
  \fi
}

\newcommand{\SW}[1]{%
  \ifmmode
    \text{\textcolor{magenta}{\textit{#1}}}%
  \else
    \textcolor{magenta}{\textit{#1}}%
  \fi
}

\newcommand{\HL}[1]{%
  \ifmmode
    \text{\textcolor{violet}{\textit{HL: #1}}}%
  \else
    \textcolor{violet}{\textit{HL: #1}}%
  \fi
}

\graphicspath{{figures/}}

\newcommand{\Tr}{\mathrm{Tr}}
\newcommand{\tr}{\mathrm{tr}}

\newcommand{\calD}{\mathcal D}

\newcommand{\Gtwo}{G^{(2)}}

\newcommand{\Real}{\operatorname{Re}}

\begin{document}

\title{Functional-Renormalization-Group Density-Matrix Functional Theory:\\
Benchmarking on the Lipkin--Meshkov--Glick Model in the Normal Phase}

\author{Sibo Wang}
\affiliation{Department of Physics and Chongqing Key Laboratory for Strongly Coupled Physics, Chongqing University, Chongqing 401331, China}
\affiliation{Department of Physics, Graduate School of Science, The University of Tokyo, Tokyo 113-0033, Japan}

\author{Samuel Degen}
\affiliation{Mani L. Bhaumik Institute for Theoretical Physics, Department of Physics and Astronomy, University of California Los Angeles, Los Angeles, CA 90095, USA}

\author{Haozhao Liang}
\email{haozhao.liang@phys.s.u-tokyo.ac.jp}
\affiliation{Department of Physics, Graduate School of Science, The University of Tokyo, Tokyo 113-0033, Japan}
\affiliation{Quark Nuclear Science Institute, The University of Tokyo, Tokyo 113-0033, Japan}
\affiliation{RIKEN Center for Interdisciplinary Theoretical and Mathematical Sciences (iTHEMS), Wako 351-0198, Japan}

\date{\today}

\begin{abstract}
We develop a functional-renormalization-group density-matrix functional theory (FRG-DMFT) that constructs the interaction-energy functional from first principles, enabling efficient, systematically improvable calculations for the many-body problem. Although one-body reduced-density-matrix functional theory provides a promising variational approach to incorporating many-body correlations into the interaction-energy functional, it can be difficult in practice because constructing the functional implicitly requires satisfying a large set of physical constraints ($N$-representability of the underlying two-body reduced density matrix). By using a formally exact renormalization group flow of density correlation functions, we demonstrate how flowing from a solvable free system constructs the interaction-energy functional without imposing such constraints. We show how this flow hierarchy and the frequency dependence of unknown higher-order correlators can be approximated in practice, then assess the physical consistency of these approximations with $N$-representability diagnostics. Using the exactly diagonalizable Lipkin--Meshkov--Glick model as a controlled benchmark, we derive and solve the renormalization group flow equations for the one-body reduced density matrix in an effective action formalism. Among the considered truncation schemes for the FRG flow equations, the maximum-entropy closure provides the best agreement with exact diagonalization for the ground-state energy, quasi-spin density, and equal-time connected two-point correlators, substantially improving upon the mean-field description. The present work demonstrates that FRG-DMFT is a practical density-matrix-functional framework for the joint description of energies, densities, and fluctuations.
\end{abstract}

\maketitle

\section{Introduction}

Density functional theory (DFT)~\cite{1964-Hohenberg-PhysRev.136.B864, 1999-Kohn-RevModPhys.71.1253} recasts the central object of the quantum many-body problem from the exponentially scaling $N$-particle wavefunction to the one-body density, whose representational complexity often scales linearly with particle number. Its reduced dimensionality and broad applicability have made DFT a powerful framework for efficient computation in condensed-matter, ultracold-atom, and nuclear physics, as well as quantum chemistry. However, reliably constructing the universal energy functional in terms of the density remains a central challenge. For electronic systems, the exact exchange-correlation functional is not known explicitly~\cite{2014-Becke-JChemPhys.140.18A301}. For nuclear systems, the situation is perhaps more troubling, as the nucleon-nucleon interaction itself is not known precisely~\cite{2024-Machleidt-PPNP}. As a result, practical calculations must depend on phenomenological functionals with adjustable parameters~\cite{2003-Bender-RevModPhys.75.121,2016-Meng-RelativisticDFT}, an approximation whose reliability can be difficult to assess. The construction of physically motivated, systematically improvable, and quantitatively predictive functionals therefore remains an important frontier in modern DFT~\cite{2010-Drut-PPNP,2019-Shen-PPNP.109.103713}.

In recent years, functional renormalization group (FRG) methods \cite{1993-Wetterich-PhysLettB.301.90} have provided a promising first-principles route towards constructing the energy functional needed for DFT. This nonperturbative framework introduces a continuous interaction scale, couples an external source to the chosen density variable, and defines an effective action via a Legendre transform of the source-dependent generating functional \cite{1994-Fukuda-ProgTheorPhys.92.833}. The ground-state energy as a functional of the density is then obtained by solving the formally exact renormalization group (RG) flow that interpolates between a solvable reference Hamiltonian and the physical interacting one~\cite{2004-Schwenk-Polonyi-arXiv}. These methods have successfully been used to construct first-principles density functionals for uniform matter, electronic systems, and systems with arbitrary spin polarization~\cite{2013-Kemler-JPhysG.40.085105, 2018-LiangHZ-PLB, 2019-Yokota-PhysRevC.99.024302, 2019-Yokota-PhysRevB.99.115106,2021-Yokota-PhysRevResearch.3.L012015, 2022-Yokota-PhysRevB.105.035105, 2023-Fraboulet-EPJA, 2024-Fraboulet-EPJA}.

The functional renormalization group flow is realized as an infinite hierarchy of coupled differential equations for correlation functions. In the context of constructing density functionals, the flow encodes density correlations, as opposed to field correlation functions in the conventional one-particle irreducible effective action formulation \cite{1993-Wetterich-PhysLettB.301.90, 2002-Berges-Phys.Rep.}. In practice, solving these equations requires truncating the infinite hierarchy, which introduces a closure scheme approximating the high-order density correlators generated by the vertex expansion of the effective action. Due to the formally exact nature of the full hierarchy, predictions from a truncated flow can, in principle, be systematically improved by retaining more of the hierarchy before truncation. Though, a well-designed closure for the problem at hand may better capture the relevant many-body information than a naive closure of a larger system of flow equations. As a result, FRG-based density-functional calculations can often achieve the desired accuracy upon flowing only a few low-order correlation functions without explicitly solving the full many-body Hamiltonian.

Despite the early success of this first-principles route to efficient predictions for the many-body problem, there are important challenges and fundamental limitations to this approach that must be addressed: On the FRG side, how to choose an efficient hierarchy closure when retaining only low-order correlations remains an open problem. Recent work made progress by highlighting the importance of maintaining physical consistency in FRG flows and their closures for simple systems, such as by avoiding spurious self-interactions and ensuring statistical consistency among retained density correlators~\cite{2026-WangSB-arXiv}. However, it is important to assess how these principles can be realized in the context of density functionals with nontrivial spatial dependence. 

On the DFT side, there remain important many-body problems for which the local one-body density is a very inefficient basic variable. The local density does not explicitly retain one-body coherences associated with the removal of a particle at one point and its creation at another, and this nonlocal information is central to the description of coherent tunneling~\cite{1997-Smerzi-PhysRevLett.79.4950}, single-particle interference~\cite{1963-Glauber-PhysRev.130.2529}, condensation~\cite{1956-Penrose-PhysRev.104.576}, and many superfluid states~\cite{1962-CNYang-RevModPhys.34.694}. Although such information is implicitly encoded in the exact density functional, it can be difficult to recover through practical density-only approximations. This limitation motivates exploring a more general functional framework in which nonlocal one-body coherences are explicitly retained.

One-body reduced-density-matrix functional theory (1RDMFT)~\cite{2014-Piris-IJQC.114.1169, 2017-Schade-EPJST.226.2677} is a natural generalization of DFT avoiding this limitation. This approach promotes the one-body reduced density matrix (1RDM) to the basic variable, whose diagonal elements give the local one-body density of DFT, and whose off-diagonal elements are the desired one-body coherences. Gilbert's theorem establishes that, for nonlocal external potentials, the ground-state wavefunction and therefore the energy are functionals of the 1RDM, which makes the 1RDM a legitimate basic variable in this setting~\cite{1975-Gilbert-PhysRevB.12.2111}. Levy and Valone subsequently demonstrated that 1RDMFT is a well-defined variational problem under a constrained search, where one minimizes the interaction energy over all many-body states consistent with a fixed 1RDM~\cite{1979-Levy-PNAS.76.6062,1980-Valone-JChemPhys.73.1344}. The variational space is therefore restricted to \(N\)-representable 1RDMs, namely those that can be obtained from at least one admissible \(N\)-particle wavefunction or statistical ensemble by tracing out \(N-1\) particles.

In 1RDMFT, all one-body contributions to the energy, including the kinetic term, are explicit linear functionals of the 1RDM. In contrast, the interaction energy is a linear functional of the two-body reduced density matrix (2RDM) and generally contains information that the 1RDM does not carry. Although the constrained search formally specifies the exact interaction-energy functional for a given 1RDM, it requires minimizing over all $N$-particle states that yield the 1RDM, so practical calculations typically approximate the functional. Several approximate interaction-energy functionals have been proposed, including natural-orbital and power functionals~\cite{1998-Goedecker-PhysRevLett.81.866,2008-Sharma-PhysRevB.78.201103,2016-Pernal-TopCurrChem.368.125,2019-Giesbertz-PhysRep.806.1}. As in standard DFT, it is not immediately clear how to assess the reliability or generalization of these approximations.

Inspired by the success of using FRG methods to construct first-principles density functionals for DFT, in this work we develop a functional-renormalization-group density-matrix functional theory (FRG-DMFT), thereby providing a new nonperturbative and systematically improvable route to constructing density-matrix functionals. This extension of the original FRG construction is straightforward for density-matrix functionals because external sources can be coupled directly to nonlocal one-body density operators~\cite{2021-Yokota-PTEP.2021.013A03}, and the flow systematically tracks how their correlations are generated as the interaction is turned on. This framework provides a promising route to efficient first-principles predictions for many-body problems which centrally depend on one-body coherences.

We benchmark this FRG-DMFT framework against the Lipkin--Meshkov--Glick model~\cite{1965-Lipkin, 1965-Meshkov-NuclPhys.62.199,1965-Glick-NuclPhys.62.211}, hereafter referred to as the Lipkin model. The Lipkin model was originally introduced as a schematic model of collective many-fermion dynamics. Owing to its collective interaction structure and well-characterized quantum critical behavior, it has subsequently become a standard testing ground for studying many-body correlations, finite-size scaling, and approximate many-body methods \cite{1983-Botet-PhysRevB.28.3955,2004-Dusuel-PhysRevLett.93.237204,2005-Dusuel-PhysRevB.71.224420,2006-Castanos-PhysRevB.74.104118, 2008-Ribeiro-PhysRevE.78.021106, 2009-Hagino-PhysRevC.80.047301, 2017-Wahlen-Strothman-JChemPhys.146.054110, 2022-Chikaoka-Chin.Phys.C, 2024-Stroberg-PhysRevC.110.044316, 2024-Luo-PhysRevC.110.014309, 2026-Bao-arXiv}. The Lipkin model has also been studied within a density-matrix functional framework, in which a semi-empirical functional of natural orbitals and occupation numbers was constructed to reproduce the ground-state energy over a range of interaction strengths and particle numbers~\cite{2009-Lacroix-PhysRevC.79.014301}.

As a first step, we restrict the present benchmark to the normal phase where the 1RDM of the collective quasi-spin degrees of freedom serves as the basic variable. Exact diagonalization then supplies reference values for the ground-state energy and equal-time correlation functions. We demonstrate that the FRG-DMFT framework can efficiently predict the energy functional and density correlator fluctuations in the Lipkin normal phase. The nontrivial frequency dependence of quasi-spin density correlators serves as a useful testing ground for FRG closures, and we demonstrate a way to extend the maximum-entropy closure of Ref.~\cite{2026-WangSB-arXiv} beyond discrete statistics. We then assess the physical consistency of the truncation schemes by checking whether the resulting solutions satisfy the $N$-representability constraints of the 1RDM and the quasi-spin algebra's Casimir constraints. The deformed strong-coupling region provides an even more stringent test of many-body methods and requires careful treatment within the FRG-DMFT framework, which we discuss in upcoming work~\cite{2026-WangSB-upcoming}.

This paper is organized as follows. Section~\ref{sec:lipkin} introduces the Lipkin Hamiltonian, its quasi-spin representation and symmetry sectors.  Section~\ref{sec:mf} reviews the mean-field normal and deformed regimes and fixes the normal-phase scope of this work.  Section~\ref{sec:frg_dmft} introduces the collective level-space 1RDM, the effective-action flow, the frequency-space hierarchy, and the three tested closures.  Section~\ref{sec:NumDet} specifies the numerical implementation.  Section~\ref{sec:results} presents the flow and endpoint benchmarks, and Sec.~\ref{sec:conclusion} summarizes the results and provides an outlook for future applications. Details of the derivation of the flow equations with vertex expansion, their transformation to frequency space, and the construction of the free initial correlators are given in Appendices~\ref{app:flow_equation}, \ref{app:Matsubara}, and \ref{app:IniCon}, respectively.

\section{Lipkin model and exact solution}
\label{sec:lipkin}

\subsection{Hamiltonian and quasi-spin representation}

\begin{figure}[!htbp]
    \centering
    \includegraphics[width=0.85\columnwidth]{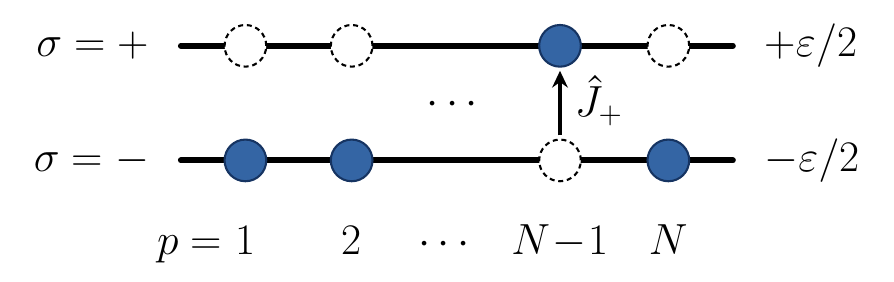}
    \caption{Illustration of the Lipkin model, where $N$ identical fermions are distributed over two $N$-fold degenerate levels. Occupied and unoccupied states are indicated by filled and empty circles, respectively. The arrow labeled with $\hat J_+$ on the $p=N-1$ level doublet illustrates one of the possible particle-hole excitations introduced in Eq.~\eqref{eq:Jpm_def}.
    }
    \label{Fig1-Lipkin}
\end{figure}

The Lipkin model, as schematically depicted in Fig.~\ref{Fig1-Lipkin}, describes a system of $N$ identical fermions distributed over two $N$-fold degenerate levels labeled with $\sigma=\pm$ and separated by an energy $\varepsilon$. The Hamiltonian reads \cite{1965-Lipkin}
\begin{equation}\label{eq:lipkin_fermion_hamiltonian}
    \hat H
    = \frac{\varepsilon}{2}\sum_{p,\sigma}\sigma\,\hat c_{p\sigma}^{\dagger}\hat c_{p\sigma}
    +\frac{V}{2}\sum_{p,p',\sigma}
    \hat c_{p\sigma}^{\dagger}\hat c_{p'\sigma}^{\dagger}
    \hat c_{p',-\sigma}\hat c_{p,-\sigma},
\end{equation}
where $p=1,\dots,N$ labels the degeneracy and $V$ is the two-body interaction strength. Here we consider the repulsive case with $V>0$. The fermionic creation and annihilation operators $\hat c^\dagger_{p\sigma}$ and $\hat c_{p\sigma}$ satisfy the usual canonical anticommutation relations
\begin{subequations}\label{eq:cdagc}
    \begin{align}
        \{\hat c_{p\sigma},\hat c^\dagger_{q\sigma'}\} =&\ \delta_{pq}\delta_{\sigma\sigma'}, \\
        \{\hat c_{p\sigma},\hat c_{q\sigma'}\} =&\ \{\hat c^\dagger_{p\sigma},\hat c^\dagger_{q\sigma'}\}=0.    
    \end{align}
\end{subequations}

Because each fixed-$p$ level doublet defines a two-level subspace, transitions between the two levels can be described by quasi-spin operators, which are defined as fermion bilinears
\begin{subequations}\label{eq:quasispin_def}
    \begin{align}
        \hat J_\pm =&\ \sum_{p=1}^{N} \hat c^\dagger_{p\pm}\hat c_{p\mp}, \label{eq:Jpm_def}\\
        \hat J_z =&\ \frac{1}{2}\sum_{p=1}^{N} \left(\hat c^\dagger_{p+}\hat c_{p+}-\hat c^\dagger_{p-}\hat c_{p-}\right). \label{eq:Jz_def}
    \end{align}
\end{subequations}
The operators $\hat J_+$ and $\hat J_-$ move a particle from one level to the other without changing the degeneracy label $p$. The operator $\hat J_z$ measures half of the occupation imbalance between the two levels. One can also define 
\begin{subequations}\label{eq:JxJy}
    \begin{align}
        \hat J_x =&\ (\hat J_++\hat J_-)/2, \\
        \hat J_y =&\ (\hat J_+-\hat J_-)/(2i).
    \end{align}
\end{subequations}
The Hamiltonian in terms of these quasi-spin operators is therefore
\begin{subequations} \label{eq:lipkin_quasispin_hamiltonian}
    \begin{align}
        \hat H =&\ \varepsilon \hat J_z + \frac{V}{2} \left(\hat J_+^2+\hat J_-^2\right) \\
        =&\ \varepsilon \hat J_z + V\left(\hat J_x^2-\hat J_y^2\right).
    \end{align}
\end{subequations}

\subsection{Exact diagonalization}

Using the relations \eqref{eq:cdagc}, one obtains the commutation relations among quasi-spin operators
\begin{subequations} \label{meq-0513-2}
    \begin{align}
        [\hat J_z,\hat J_\pm] =&\ \pm \hat J_\pm,\\
        [\hat J_+,\hat J_-] =&\ 2\hat J_z, \\
        [\hat J_a,\hat J_b] =&\ i\epsilon_{abc}\hat J_c,
    \end{align}
\end{subequations}
where $a,b,c \in \{x, y, z\}$, $\epsilon_{abc}$ is the Levi-Civita symbol with $\epsilon_{xyz}=+1$, and repeated spatial indices are summed. The quadratic Casimir operator of the quasi-spin algebra is
\begin{equation}
    \hat{\bm J}^2
    = \hat J_x^2+\hat J_y^2+\hat J_z^2
    = \hat J_z^2
    +\frac{1}{2}\left(\hat J_+\hat J_-+\hat J_-\hat J_+\right).
\end{equation}
Since $\hat{\bm J}^2$ commutes with each quasi-spin generator, it is easy to show that the Hamiltonian \eqref{eq:lipkin_quasispin_hamiltonian} commutes with $\hat{\bm J}^2$,
\begin{equation}
    [\hat H,\hat{\bm J}^2] = 0.
\end{equation}
Therefore, the Hamiltonian can be diagonalized in a basis with fixed total quasi-spin $j$. Choose the basis states as 
\begin{equation}
    |j,m\rangle, \qquad m=-j,-j+1,\cdots,j,
\end{equation}
where $m$ is the eigenvalue of $\hat J_z$. By Eq.~\eqref{eq:Jz_def}, $m$ physically represents half the population difference between two single-particle levels. With 
\begin{subequations}
    \begin{align}
        \hat{\bm J}^2 |j,m\rangle =&\ j(j+1)|j,m\rangle,\\
        \hat J_z |j,m\rangle =&\ m |j,m\rangle,\\
        \hat J_\pm |j,m\rangle =&\ \sqrt{(j\mp m)(j\pm m+1)}\,|j,m\pm1\rangle,
    \end{align}
\end{subequations}
the nonzero Hamiltonian matrix elements are
\begin{subequations}\label{eq:Lipkin_matrix_elements}
\begin{align}
    \langle j,m|\hat H|j,m\rangle &= \varepsilon m,\\
    \langle j,m+2|\hat H|j,m\rangle &= \frac{V}{2} \sqrt{(j-m)(j-m-1)} \nonumber\\
            &\quad\times \sqrt{(j+m+1)(j+m+2)},\\
    \langle j,m-2|\hat H|j,m\rangle &= \frac{V}{2} \sqrt{(j+m)(j+m-1)} \nonumber\\
            &\quad\times \sqrt{(j-m+1)(j-m+2)}.
\end{align}
\end{subequations}

In principle, the energy spectra can be obtained independently for different values of $j$. Note that the noninteracting ground state corresponds to all particles occupying the lower level, giving $m=-N/2$, which has the maximal possible magnitude of $m$. Since the interaction preserves $\hat{\bm J}^{\,2}$, the true ground state, which is adiabatically connected to this noninteracting reference state, remains in the same $j$-sector. We therefore restrict our following calculations to the maximal quasi-spin sector
\begin{equation}
    j=j_\text{max}=\frac{N}{2},
\end{equation}
whose Hilbert-space dimension is $2j+1=N+1$.

The diagonalization can be further simplified because the operator $\hat J_+^2+\hat J_-^2$ changes $m$ by $\pm2$ and therefore preserves the parity of the particle-hole excitation number $j+m$. We define the corresponding particle-hole parity operator as
\begin{equation}\label{eq:Lipkin_parity_operator}
    \hat\Pi = e^{i\pi(j+\hat J_z)},
\end{equation}
which acts on $|j,m\rangle$ as
\begin{equation}
    \hat\Pi|j,m\rangle = (-1)^{j+m}|j,m\rangle.
\end{equation}
In this definition, the free ground state $|j,-j\rangle$ has even parity and zero particle-hole excitations. The parity transformation of the quasi-spin operators is
\begin{equation}
    \hat\Pi^\dagger \hat J_x\hat\Pi=-\hat J_x,\quad
    \hat\Pi^\dagger \hat J_y\hat\Pi=-\hat J_y,\quad
    \hat\Pi^\dagger \hat J_z\hat\Pi=\hat J_z.
\end{equation}
Consequently, the Hamiltonian commutes with $\hat\Pi$ 
\begin{equation}
    [\hat H, \hat\Pi] = 0. 
\end{equation}
The Hilbert space therefore decomposes into invariant even- and odd-parity blocks, and the Hamiltonian can be diagonalized independently in each block. Furthermore, as the ground state at finite $N$ can be chosen as a parity eigenstate, the expectation values of parity-odd operators, including the transverse quasi-spin components $\hat J_x, \hat J_y$, vanish.

With these symmetry properties established, we are now ready to derive the exact analytic energy spectra of the Lipkin Hamiltonian \eqref{eq:lipkin_quasispin_hamiltonian} for small $N$ using the matrix elements from Eq.~\eqref{eq:Lipkin_matrix_elements}. For $N=8$, the parity-resolved eigenvalues in the maximal quasi-spin sector are~\cite{1965-Lipkin}
\begin{subequations}\label{meq-0607-1}
\begin{align}
    \frac{E_\text{even}}{\varepsilon}
    =&\ 0,\ \pm \left[ 10+\frac{118}{8^2}\chi^2 
      \pm 6\left(1-\frac{2}{8^2}\chi^2+\frac{225}{8^4}\chi^4\right)^{\frac{1}{2}} \right]^{\frac{1}{2}},\\
    \frac{E_\text{odd}}{\varepsilon}
    =&\ \pm \left[ 5+\frac{113}{8^2}\chi^2 \pm 4\left(1+\frac{38}{8^2}\chi^2
      + \frac{550}{8^4}\chi^4\right)^{\frac{1}{2}} \right]^{\frac{1}{2}},
\end{align}
\end{subequations}
where $\chi\equiv NV/\varepsilon$ is the dimensionless interaction strength. The full spectrum is the union of the even- and odd-parity spectra.

\section{Mean-field normal and deformed phases} \label{sec:mf}

\subsection{Mean-field approximation}

Mean-field (MF) theory treats the many-body problem variationally by restricting the trial wavefunction to a simple family of product states. We choose the following standard mean-field ansatz~\cite{1983-Botet-PhysRevB.28.3955}
\begin{equation} \label{eq:spin_coherent_state}
    |\theta,\phi\rangle
    = \prod_{p=1}^{N} \left[ \cos\frac{\theta}{2}\,\hat c_{p+}^{\dagger} 
        + e^{i\phi}\sin\frac{\theta}{2}\,\hat c_{p-}^{\dagger} \right]|0\rangle,
\end{equation}
which is a single determinant that coherently mixes the two Lipkin levels for every degeneracy label $p$. The physical meaning of the two parameters $\theta\in[0,\pi], \phi\in[0,2\pi]$ can be understood in terms of the direction of the total angular momentum $\bm{\hat{J}}$
\begin{subequations} \label{eq:mf_spin}
\begin{equation}
    \langle \hat{\bm J} \rangle_{\rm MF} \equiv \langle \theta, \phi|\hat{\bm J}|\theta, \phi\rangle = j \bm{n},
\end{equation}
where 
\begin{equation}
    \bm{n} \equiv (\sin\theta\cos\phi,\sin\theta\sin\phi,\cos\theta).
\end{equation}
\end{subequations}
With the MF ansatz \eqref{eq:spin_coherent_state}, the energy surface (i.e. the expectation value of the Hamiltonian \eqref{eq:lipkin_quasispin_hamiltonian}) as a function of the orientation $(\theta,\phi)$ reads
\begin{equation}\label{meq-0520-2}
    E_{\rm MF}(\theta,\phi) 
    = \varepsilon j \cos\theta + V j\left( j -\frac{1}{2} \right) \sin^2\theta \cos 2\phi.
\end{equation}
Defining the $j$-dependent dimensionless effective interaction strength as
\begin{equation}\label{eq:Lipkin_thermo_chi}
    \chi_j\equiv \left( 1-\frac{1}{2j}\right) \chi = \left( 1-\frac{1}{2j}\right) \frac{NV}{\varepsilon},
\end{equation}
the dimensionless MF energy for finite $j$ is
\begin{align}\label{meq-0520-6}
        \frac{E_{\rm MF}(\theta,\phi)}{\varepsilon j}
        =&\ \cos\theta + \frac{\chi}{2}\left(1-\frac{1}{2j}\right)\sin^2\theta \cos 2\phi \notag \\
        =&\ \cos\theta + \frac{\chi_j}{2}\sin^2\theta \cos 2\phi.
\end{align}

\begin{figure}[t]
    \centering
    \includegraphics[width=1.0\columnwidth]{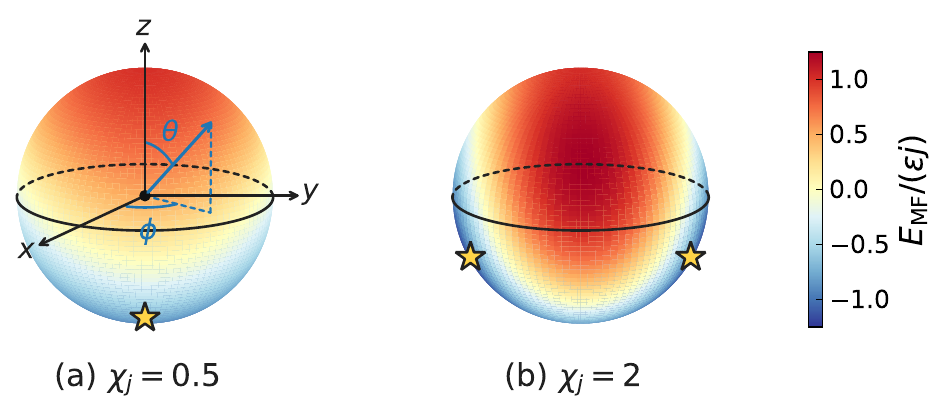}
    \caption{MF energy surfaces of the Lipkin model on the quasi-spin sphere for $N=8$ with effective interaction strength (a) $\chi_j=0.5$ (normal phase) and (b) $\chi_j = 2$ (deformed phase). The minima are denoted with stars. The present work focuses on the normal phase, and the deformed phase is shown only for completeness.}
    \label{Fig2-Lipkin}
\end{figure}

For a given particle number $N$, and hence the total angular momentum $j = j_\text{max}= N/2$, the MF approximation for the ground state is obtained by minimizing $E_{\rm MF}(\theta,\phi)$ in the two-dimensional space of $(\theta, \phi)$. The optimal azimuthal angle $\phi$ is easy to choose as $\phi=\pi/2$ or $\phi=3\pi/2$ for $V>0$ to have $\cos2\phi = -1$. The remaining minimization is only with respect to the polar angle $\theta$, i.e., with respect to how far the quasi-spin tilts away from the $z$ axis. For weak interactions with $\chi_j \leq 1$, the global minimum is found at the south pole with $\theta_*=\pi$. For strong interactions with $\chi_j \geq 1$, two degenerate global minima emerge at $\cos\theta_*=-1/\chi_j$. As a consequence, the finite-$j$ MF ground-state energy is
\begin{equation}\label{eq:Lipkin_MF_ground_energy}
    \frac{E_{\rm MF}}{\varepsilon j}
    =
    \begin{cases}
        -1, & \chi_j\le 1,\\[2mm]
        -\dfrac{1}{2}\left(\chi_j+\dfrac{1}{\chi_j}\right), & \chi_j\ge 1.
    \end{cases}
\end{equation}
Figure \ref{Fig2-Lipkin} shows the MF energy surface of the Lipkin Hamiltonian for two representative values of the effective interaction strength. Panel (a) shows the weak-coupling case at $\chi_j=0.5$, where the unique minimum is located at the south pole. Panel (b) shows the strong-coupling case at \(\chi_j=2\), where the south-pole minimum splits into two degenerate, symmetry-related minima on the quasi-spin sphere, both lying in the \(yz\)-plane.

\subsection{Phase transition}

Minimizing the MF energy surface in Eq.~\eqref{meq-0520-6} yields a normal solution for $\chi_j\leq1$ and two symmetry-related deformed solutions for $\chi_j\geq1$. This transition can be more clearly identified by examining the expectation values of the quasi-spin operators. For $\chi_j\leq1$, the expectation values of $\hat J_a$ with $a = x,y,z$ are
\begin{equation}
    \frac{\langle \hat J_x\rangle_\text{MF}}{j} = 0, \quad 
    \frac{\langle \hat J_y\rangle_\text{MF}}{j} = 0, \quad 
    \frac{\langle \hat J_z\rangle_\text{MF}}{j} = -1.
\end{equation}
At the MF level, this branch is called the \emph{normal phase} because all particles occupy the lower level, the quasi-spin points along $-z$, and the transverse transition density vanishes. For $\chi_j\geq1$, the corresponding expectation values of $\hat J_a$ are
\begin{equation}
    \frac{\langle \hat J_x\rangle_{\rm MF}}{j} = 0,\quad 
    \frac{\langle \hat J_y\rangle_{\rm MF}}{j} = \pm\sqrt{1-\frac{1}{\chi_j^2}}, \quad 
    \frac{\langle \hat J_z\rangle_{\rm MF}}{j} = -\frac{1}{\chi_j}.
\end{equation}
This branch is called the \emph{deformed phase} because the quasi-spin tilts away from $-z$ into the transverse plane, producing a nonzero transverse transition density and a coherent mixture of the two levels. The two degenerate MF minima are interchanged by the particle-hole parity transformation, $\hat\Pi^\dagger \hat J_y\hat\Pi=-\hat J_y$, while leaving the energy invariant. Choosing either minimum therefore yields a nonzero transverse density and spontaneously breaks this parity symmetry at the MF level.

At the critical coupling
\begin{equation}\label{eq:MFchij1}
    \chi_{j,c}=1,
\end{equation}
the normal and deformed branches of $E_{\rm MF}/(\varepsilon j)$ and their first derivatives with respect to $\chi_j$ join continuously, whereas their second derivatives are discontinuous. Thus, MF theory predicts a second-order quantum phase transition from the normal phase to the deformed phase. For any finite $N$, however, exact diagonalization yields a smooth, analytic ground-state energy and observables without a nonanalytic transition. The MF singularity is therefore replaced by a finite-size crossover in the exact solution, which becomes increasingly sharp as $N$ increases. The thermodynamic limit of the Lipkin model is taken by sending $N\rightarrow\infty$ while fixing $\chi=NV/\varepsilon$, namely scaling the interaction strength $V\propto N^{-1}$. This so-called Kac scaling compensates for the $\mathcal{O}(N^2)$ all-to-all interactions and keeps the ground-state energy extensive~\cite{1963-Kac-JMathPhys.4.216}. Accordingly, $\chi_j\to\chi$ as $N\to\infty$, and the location of the finite-$N$ crossover approaches the MF critical point \eqref{eq:MFchij1} at $\chi=1$.

\section{FRG-DMFT formulation}
\label{sec:frg_dmft}

\subsection{Collective density matrix}

In the quasi-spin basis, the interaction of the Lipkin Hamiltonian \eqref{eq:lipkin_quasispin_hamiltonian} can be written as
\begin{equation}\label{eq:interaction-hamiltonian}
    \hat H_{\rm int} = V\sum_{a,b=x,y,z}Q_{ab}\hat J_a\hat J_b, \quad Q=\mathrm{diag}(1,-1,0).
\end{equation}
If one attempts to describe the model with only one scalar density channel, the corresponding quasi-spin interaction would have the form $g(\bm u\cdot\hat{\bm J})^2$, where $\bm u$ is an arbitrary unit vector specifying the chosen density channel. Its interaction matrix $g\,\bm u\bm u^{\mathsf T}$ has rank one and eigenvalues $\{g,0,0\}$ up to ordering. The Lipkin matrix $Q$, however, has rank two and signature $\{1,-1,0\}$. This mismatch cannot be removed by any unitary rotation of the two Lipkin levels, which preserves the eigenvalues of $Q$. Therefore, the minimal density variable must retain the level-space transition information carried by multiple quasi-spin components.

Define the collective level-space density-matrix operator
\begin{subequations}
\begin{equation} \label{eq:density_operator_matrix}
    \hat\rho_{\sigma\sigma'}  = \sum_{p=1}^{N}\hat c_{p\sigma}^{\dagger}\hat c_{p\sigma'}.
\end{equation}
Explicitly,
\begin{equation}
    \hat \rho = \sum_{p=1}^N \begin{pmatrix}
        \hat c^\dagger_{p+}\hat c_{p+} & \hat c^\dagger_{p+}\hat c_{p-} \\
        \hat c^\dagger_{p-}\hat c_{p+} & \hat c^\dagger_{p-}\hat c_{p-}
    \end{pmatrix},
\end{equation}
\end{subequations}
where $\hat\rho$ is understood to be a matrix with elements $\hat\rho_{\sigma \sigma'}$. Any $2\times2$ Hermitian matrix can be expanded in the basis of the unit matrix $\mathbb{I}$ and the Pauli matrices $\sigma_x, \sigma_y, \sigma_z$, giving 
\begin{equation} \label{eq:rho_pauli_expansion}
    \hat\rho = \frac{\hat N}{2}\mathbb I +\hat J_x\sigma_x-\hat J_y\sigma_y+\hat J_z\sigma_z, 
\end{equation}
where the minus sign in the $\sigma_y$ term follows from the convention for $\hat J_y$ in Eq.~\eqref{eq:JxJy}. Therefore, at fixed particle number, the expectation value $\langle\hat\rho\rangle$ contains the same information as the quasi-spin density vector $\bm s \equiv \langle\hat{\bm J}\rangle$.

To establish the connection between the collective density-matrix operator $\hat{\rho}$ and the usual 1RDM, we start from the \(N\)-particle density operator \(\hat\rho^{(N)}=\sum_\nu w_\nu|\Psi_\nu^{(N)}\rangle\langle\Psi_\nu^{(N)}|\), where \(\{|\Psi_\nu^{(N)}\rangle\}\) are orthonormal \(N\)-particle states, \(w_\nu\geq0\), and \(\sum_\nu w_\nu=1\). The 1RDM for the Lipkin model is defined as
\begin{equation}\label{eq:full_1rdm_def}
    {}^{1}D_{p\sigma,\,p'\sigma'}
    = \Tr_N\!\left( \hat\rho^{(N)} \hat c^\dagger_{p'\sigma'} \hat c_{p\sigma} \right).
\end{equation}
Here $\Tr_N$ denotes the trace over the full $N$-particle Hilbert space. By summing over the $p$ indices, we define
\begin{equation} \label{eq:collective_1rdm}
    \calD^{(1)}_{\sigma\sigma'} \equiv \sum_{p=1}^{N}{}^1D_{p\sigma',p\sigma}
    = \Tr_N\left[ \hat\rho^{(N)} \sum^N_{p=1} \hat c_{p\sigma}^{\dagger}\hat c_{p\sigma'} \right],
\end{equation}
which is simply the expectation value of $\hat\rho$. Hence, when the matrix indices are suppressed,
\begin{equation} \label{eq:collective_1rdm_pauli}
    \langle\hat\rho\rangle = \calD^{(1)}
    = \frac{N}{2}\mathbb I +s_x\sigma_x-s_y\sigma_y+s_z\sigma_z. 
\end{equation}
In short, the expectation value of the density matrix $\langle\hat\rho\rangle$ is the collective level-space representation of the full 1RDM.
  
\begin{widetext}

\subsection{Effective action and formally exact flow equation}

Having established the density matrix $\langle \hat \rho \rangle$, or equivalently the quasi-spin density $\bm{s}$, as the basic density variable, we now formulate the Lipkin model using fermionic coherent-state path integrals. In this representation, the operators $\hat c_{p\sigma}$ and $\hat c^\dagger_{p\sigma}$ are replaced by the corresponding Grassmann numbers $c_{p\sigma}(\tau)$ and $\bar c_{p\sigma}(\tau)$. Here, $\tau\in [0,\beta]$ denotes the imaginary time and $\beta=1/T$ is the inverse temperature. Consequently, the quasi-spin densities are now written as
\begin{subequations}
    \begin{alignat}{2}
        J_+(\tau)&=\sum_p\bar c_{p+}(\tau)c_{p-}(\tau), \quad
        J_-(\tau)=\sum_p\bar c_{p-}(\tau)c_{p+}(\tau), \\
        J_x(\tau)&=\frac{J_+(\tau)+J_-(\tau)}{2}, \qquad
        J_y(\tau)=\frac{J_+(\tau)-J_-(\tau)}{2i}, \\
        J_z(\tau)&=\frac{1}{2}\sum_p \left[ \bar c_{p+}(\tau)c_{p+}(\tau) - \bar c_{p-}(\tau)c_{p-}(\tau) \right].&&
    \end{alignat}
\end{subequations}
The Grassmann-variable representation of the collective level-space density matrix and its conjugate matrix-valued source are defined by
\begin{equation}
    \rho_{\gamma\delta}(\tau) =\sum_p\bar c_{p\gamma}(\tau)c_{p\delta}(\tau),
    \qquad
    \mathsf h_{\gamma\delta}(\tau) =\frac{1}{2}\sum_{a=x,y,z} h_a(\tau)\,(\sigma_a)_{\gamma\delta},
\end{equation}
where \(\gamma,\delta=\pm\) label the two single-particle levels, \(p\) labels their degeneracy, and \(\sigma_x,\sigma_y,\sigma_z\) are the Pauli matrices acting in the two-dimensional level space.

We introduce a flow parameter $\lambda\in[0,1]$ that multiplies the interaction strength $V$ to connect between a free and an interacting system, and we couple the external source matrix $\mathsf h_{\gamma\delta}$ to the collective level-space density matrix $\rho_{\gamma\delta}$, which can be compactly written as $\sum_{\gamma, \delta}\mathsf h_{\gamma\delta} \rho_{\gamma\delta} = \operatorname{Tr}\!\left[ \mathsf h^{\mathsf T}\rho \right]$. This enables using functional renormalization group methods to turn on the interaction \eqref{eq:interaction-hamiltonian} and flow from a solvable reference system to the fully interacting one. The resulting source-dependent partition function is 
\begin{equation}
    Z_\lambda[\mathsf h]
    = \int \mathscr{D} [\bar c,c]\,
    \exp\left\{ -S_\lambda[\bar c,c] +\int_0^\beta d\tau\, \operatorname{Tr}\!\left[ \mathsf h^{\mathsf T}(\tau)\rho(\tau) \right] \right\},
\end{equation}
where the Euclidean action is 
\begin{equation}\label{meq-0706-3}
    S_\lambda[\bar c,c]
    = \int_0^\beta d\tau \left\{  \sum_{p\sigma}\bar c_{p\sigma}(\tau)\partial_\tau c_{p\sigma}(\tau)
        + \varepsilon J_z(\tau) + \lambda V\left[J_x^2(\tau)-J_y^2(\tau)\right] \right\}.
\end{equation}

Using the Pauli-matrix representation of the quasi-spin operators, the matrix source term can equivalently be expressed as
\begin{equation}
    \operatorname{Tr}\!\left[ \mathsf h^{\mathsf T}(\tau)\rho(\tau) \right]
    =\sum_{a=x,y,z}h_a(\tau)J_a(\tau).
\end{equation}
The partition function may therefore also be written in the equivalent quasi-spin form
\begin{equation}\label{meq-0517-1}
    Z_\lambda[\bm h]
    = \int\mathscr{D}[\bar c,c]\, \exp\left\{ -S_\lambda[\bar c,c] + \int_0^\beta d\tau\,h_a(\tau)J_a(\tau) \right\}.
\end{equation}
Hereafter, a repeated quasi-spin label is understood to be summed over $x$, $y$, and $z$: $X_a Y_a \equiv \sum_{a\in\{x,y,z\}} X_a Y_a$. In contrast to the conventional FRG-DFT formulation, where the external source couples to a single density variable, here the sources couple to the three independent quasi-spin components of the collective level-space density matrix. Since the trace of this density matrix is fixed by the particle number, these three components contain all of its nontrivial independent information.
 
For a normal-ordered operator $\hat{\mathcal O}$, its Grassmann-variable representation $\mathcal O[\bar c,c]$ is obtained by replacing creation and annihilation operators with $\bar c$ and $c$, respectively. The corresponding thermal average at fixed $\lambda$ and source $\bm h$ is
\begin{equation}
    \langle \mathcal O[\bar c,c]\rangle_{\lambda,\bm h}
    \equiv
    \frac{1}{Z_\lambda[\bm h]}
    \int\mathscr D[\bar c,c]\, 
    \mathcal O[\bar c,c]\,
    \exp\left\{
        -S_\lambda[\bar c,c]
        +\int_0^\beta d\tau\,h_a(\tau)J_a(\tau)
    \right\}.
\end{equation}
We define the generating functional of connected quasi-spin density correlation functions by
\begin{equation}
    W_\lambda[\bm h]\equiv \ln Z_\lambda[\bm h].
\end{equation}
Functional differentiation with respect to the sources then gives the quasi-spin density and the connected two-point correlator:
\begin{align} 
    s_{\lambda,a}(\tau)
    =&\  \frac{\delta W_\lambda[\bm h]}{\delta h_a(\tau)} 
        = \langle J_a(\tau)\rangle_{\lambda,\bm h}, \label{eq:Lipkin_s_def} \\ 
    G^{(2)}_{\lambda,ab}(\tau,\tau')
    =&\  \frac{\delta^2 W_\lambda[\bm h]}{\delta h_a(\tau)\delta h_b(\tau')}
        = \langle \mathcal{T}_\tau J_a(\tau)J_b(\tau')\rangle_{\lambda,\bm h} 
          - s_{\lambda,a}(\tau) s_{\lambda,b}(\tau'). \label{eq:Lipkin_G2_def}
\end{align}
The dependence of \(s_{\lambda,a}\) and \(G^{(2)}_{\lambda,ab}\) on the source \(\bm h\) is left implicit, while the time-ordering symbol $\mathcal{T}_\tau$ is required because the quasi-spin components do not generally commute at equal times.

The effective action for the quasi-spin density is defined via the Legendre transform
\begin{equation}\label{eq:Lipkin_Gamma_def}
    \Gamma_\lambda[\bm s]
    = \sup_{\bm h} \left[ \int_0^\beta d\tau\, h_a(\tau)s_a(\tau) - W_\lambda[\bm h] \right].
\end{equation}
Here \(\bm s\) is the prescribed Legendre variable and is held fixed independent of \(\lambda\). For each \(\lambda\), the supremum source that yields the prescribed quasi-spin density is chosen to satisfy
\begin{equation}
    h_{\lambda,a}^{\rm sup}[\bm s](\tau) = \frac{\delta \Gamma_\lambda[\bm s]}{\delta s_a(\tau)}.
\end{equation}
The second-order functional derivative of the effective action is denoted by 
\begin{equation}
    \Gamma^{(2)}_{\lambda, ab}(\tau, \tau') = \frac{\delta^2 \Gamma_\lambda[\bm s]}{\delta s_a(\tau) \delta s_b(\tau') }.
\end{equation}
On the nonsingular response subspace, the inverse relation between the second derivatives of $W_\lambda$ and $\Gamma_\lambda$ is
\begin{equation}\label{eq:Lipkin_G2_inverse}
    \int_0^\beta d\tau'' G^{(2)}_{\lambda,ab}(\tau,\tau'')  \Gamma^{(2)}_{\lambda,bc}(\tau'',\tau')
    = \delta_{ac}\delta(\tau-\tau').
\end{equation}
In compact notation, the above relation can be written as $G^{(2)}_\lambda = \left(\Gamma_\lambda^{(2)}\right)^{-1}$, where the inverse is taken in the combined space of quasi-spin indices and imaginary time.

Since \(\hat H_\lambda\) is independent of imaginary time, the equilibrium system is invariant under imaginary-time translations, and the physical no-source density is static. Restricting the effective action to static density configurations, \(s_a(\tau)=s_a\), we define the zero-temperature energy functional as
\begin{equation}\label{eq:Elambda}
    E_\lambda[\bm s]
    = \lim_{\beta\to\infty} \frac{1}{\beta}\Gamma_\lambda[\bm s].
\end{equation}
For such static configurations, the corresponding supremum source is also independent of imaginary time. The physical ground state in the absence of an external source is therefore determined by
\begin{equation}\label{eq-sbar}
    \left. \frac{\delta\Gamma_\lambda[\bm s]} {\delta s_a(\tau)} \right|_{\bm s=\bar{\bm s}_\lambda}
    = h^\text{sup}_{\lambda,a}[\bar{\bm s}_\lambda] = 0.
\end{equation}
Here $\bar{\bm s}_\lambda$ denotes the physical no-source ground-state quasi-spin density at the given value of $\lambda$. Unlike the prescribed Legendre variable \(\bm s\) in Eq.~\eqref{eq:Lipkin_Gamma_def}, which is held fixed when taking the \(\lambda\) derivative, the physical stationary density \(\bar{\bm s}_\lambda\) generally evolves with \(\lambda\). In the static zero-temperature limit this leads to the variational principle
\begin{equation}\label{meq-0706-2}
    \left. \frac{\partial E_\lambda   [\bm s]}{\partial s_a} \right|_{\bm s =    \bar{\bm s}_\lambda} = 0.
\end{equation}

We now derive the formally exact flow equation. The Legendre transform \eqref{eq:Lipkin_Gamma_def} is evaluated at the source $\bm h_\lambda^{\rm sup}[\bm s]$ that gives the prescribed density. At fixed $\bm s$, differentiating the Legendre transform with respect to $\lambda$, while accounting for the $\lambda$-dependence of the supremum source, gives
\begin{equation}\label{meq-0604-5}
    \partial_\lambda \Gamma_\lambda[\bm s]
    = \int_0^\beta d\tau\,\partial_\lambda h_{\lambda,a}^{\rm sup}(\tau)s_a(\tau) -\partial_\lambda W_\lambda[\bm h_\lambda^{\rm sup}]
        -\int_0^\beta d\tau\, \left. \frac{\delta W_\lambda}{\delta h_a(\tau)} \right|_{\bm h=\bm h_\lambda^{\rm sup}[\bm s]}
            \partial_\lambda h_{\lambda,a}^{\rm sup}(\tau).
\end{equation}
By the defining property of the supremum source,
\begin{equation}
    \left. \frac{\delta W_\lambda}{\delta h_a(\tau)} \right|_{\bm h=\bm h_\lambda^{\rm sup}[\bm s]} = s_a(\tau),
\end{equation}
the two terms containing $\partial_\lambda h_{\lambda,a}^{\rm sup}$ cancel, resulting in
\begin{equation}\label{eq:Lipkin_Legendre_lambda_derivative}
    \partial_\lambda \Gamma_\lambda[\bm s]
    = -\left. \partial_\lambda W_\lambda[\bm h] \right|_{\bm h=\bm h_\lambda^{\rm sup}[\bm s]}.
\end{equation}
From the partition function defined in Eq.~\eqref{meq-0517-1}, $\partial_\lambda W_\lambda[\bm h]$ can be expressed as a thermal average
\begin{equation}
    \partial_\lambda W_\lambda[\bm h]
    = -\left\langle \partial_\lambda S_\lambda[\bar c,c] \right\rangle_{\lambda,\bm h}.
\end{equation}
Therefore 
\begin{equation}\label{eq:Lipkin_flow_general}
    \partial_\lambda \Gamma_\lambda[\bm s]
    = \left\langle \partial_\lambda S_\lambda[\bar c,c] \right\rangle_{\lambda,\bm h^{\rm sup}_\lambda}.
\end{equation}
From Eq.~\eqref{meq-0706-3}, the $\lambda$-dependence of $S_\lambda$ comes only from the interaction part, 
\begin{equation}
    \partial_\lambda S_\lambda[\bar c,c]
    = V\int_0^\beta d\tau\, \left[J_x^2(\tau)-J_y^2(\tau)\right].
\end{equation}
Substituting this into Eq.~\eqref{eq:Lipkin_flow_general}, one finds
\begin{equation}\label{eq:Lipkin_flow_expectation}
    \partial_\lambda \Gamma_\lambda[\bm s]
    = V\int_0^\beta d\tau\, \left[ \langle J_x^2(\tau)\rangle_{\lambda,\bm h^{\rm sup}_\lambda} 
        - \langle J_y^2(\tau)\rangle_{\lambda,\bm h^{\rm sup}_\lambda} \right].
\end{equation}
For the diagonal channels entering the interaction, the equal-time expectation values in Eq.~\eqref{eq:Lipkin_flow_expectation} are obtained from the point-split connected correlators as
\begin{equation}
    \langle J_a^2(\tau)\rangle_{\lambda,\bm h^{\rm sup}_\lambda}
    = G^{(2)}_{\lambda,aa}(\tau,\tau^+) + s_a^2(\tau),
\end{equation}
where the equal-time prescription is
\begin{equation}
    G^{(2)}_{\lambda,aa}(\tau,\tau^+)
    \equiv \lim_{\eta\to0^+} \left[ \langle \mathcal{T}_\tau J_a(\tau)J_a(\tau+\eta) \rangle_{\lambda,\bm h^{\rm sup}_\lambda} 
        - s_a(\tau)s_a(\tau+\eta) \right].
\end{equation}
Thus the formally exact flow equation for the effective action is
\begin{equation}\label{eq:Lipkin_flow_G2}
    \partial_\lambda \Gamma_\lambda[\bm s] 
    = V\int_0^\beta d\tau\, \left[ G^{(2)}_{\lambda,xx}(\tau,\tau^+) - G^{(2)}_{\lambda,yy}(\tau,\tau^+) 
        + s_x^2(\tau)-s_y^2(\tau) \right].
\end{equation}

The flow equation \eqref{eq:Lipkin_flow_G2} can be expressed in a compact way. We collect the quasi-spin label and imaginary time into one composite label, $i\equiv(a,\tau), s_i\equiv s_a(\tau)$. A repeated composite label denotes summation over the quasi-spin index and integration over imaginary time:
\begin{equation}
    A_iB_i \equiv \sum_{a=x,y,z}\int_0^\beta d\tau\, A_a(\tau)B_a(\tau).
\end{equation}
Labeling $i=(a,\tau)$ and $j=(b,\tau')$, the local interaction kernel in Eq.~\eqref{eq:Lipkin_flow_G2} can be written as $R_{ij} \equiv R_{a\tau,b\tau'} = VQ_{ab}\delta(\tau-\tau')$ with $Q_{ab} \equiv \delta_{ax}\delta_{bx}-\delta_{ay}\delta_{by}$. Explicitly, one has
\begin{equation}
        R_{ij} s_i s_j 
        = \sum_{ab}\int^\beta_0 d\tau \int^\beta_0 d\tau'\, VQ_{ab}\delta(\tau-\tau') s_a(\tau) s_b(\tau')
        = V \int^\beta_0 d\tau \, [s^2_x(\tau) - s^2_y(\tau)].
\end{equation}
Similarly, $R_{ij}G^{(2)}_{\lambda,ij}$ denotes the same contraction, with the coincident-time limit understood as $\tau' \rightarrow \tau^+$,
\begin{equation}
    R_{ij} G^{(2)}_{\lambda,ij}
    = \sum_{ab} \int^\beta_0 d\tau \int^\beta_0 d\tau' VQ_{ab} \delta(\tau-\tau') G^{(2)}_{\lambda,ab}(\tau,\tau') 
    = V \int^\beta_0 d\tau [G^{(2)}_{\lambda,xx}(\tau,\tau^+) - G^{(2)}_{\lambda,yy}(\tau,\tau^+)].
\end{equation}
Finally, with this convention, Eq.~\eqref{eq:Lipkin_flow_G2} becomes
\begin{equation}\label{eq:Lipkin_flow_compact}
    \partial_\lambda\Gamma_\lambda[\bm s]
    = R_{ij}\left(G^{(2)}_{\lambda,ij} + s_i s_j\right).
\end{equation}

\subsection{Vertex expansion and frequency-space hierarchy}

Functional differentiation of the flow equation~\eqref{eq:Lipkin_flow_compact} generates a hierarchy for the functional derivatives of $\Gamma_\lambda$, or equivalently for the connected density correlators. This is seen clearly with the vertex expansion
\begin{equation}\label{eq:Lipkin_vertex_expansion}
    \Gamma_\lambda[\bm s]
    = \Gamma_\lambda[\bar{\bm s}_\lambda] + h_{\lambda,i}\delta s_i
        + \frac{1}{2}\Gamma^{(2)}_{\lambda,ij}\delta s_i\delta s_j + \cdots.
\end{equation}
Here $\bar{\bm s}_\lambda$ is the expansion point and $\delta s_i=s_i-\bar s_{\lambda,i}$. For the physical no-source trajectory, $\bar{\bm s}_\lambda$ is the density for which the supremum source in the Legendre transform \eqref{eq:Lipkin_Gamma_def} vanishes, as seen in Eq.~\eqref{eq-sbar}. In compact notation this condition is written as $h_{\lambda,i}[\bar{\bm s}_\lambda]=0$. The expansion coefficients in Eq.~\eqref{eq:Lipkin_vertex_expansion} are defined as 
\begin{equation}
    \Gamma^{(n)}_{\lambda,i_1\cdots i_n}
    = \left. \frac{\delta^n \Gamma_\lambda[\bm s]}{\delta s_{i_1}\cdots\delta s_{i_n}} \right|_{\bm s = \bar{\bm s}_\lambda}.
\end{equation}
For future use we also denote the connected correlators generated by source derivatives of \(W_\lambda[\bm h]\) along the physical no-source trajectory as
\begin{equation}\label{meq-0518-1}
    G^{(n)}_{\lambda,i_1\cdots i_n}
    =
    \left.
    \frac{\delta^n W_\lambda[\bm h]}
    {\delta h_{i_1}\cdots\delta h_{i_n}}
    \right|_{
        \bm h=\bm h_\lambda^{\rm sup}[\bar{\bm s}_\lambda]=0
    }.
\end{equation}

With the vertex expansion \eqref{eq:Lipkin_vertex_expansion}, the flow equations for the energy, the one-point density, the two-point correlator, and higher-order correlators are
\begin{subequations}\label{eq:flow_equaitons_coor}
    \begin{align}
        \frac{dE_\lambda}{d\lambda}
        =&\ \lim_{\beta\to\infty} \frac{1}{\beta} R_{ij}  
            \left( \bar s_{\lambda,i}\bar s_{\lambda,j} + G^{(2)}_{\lambda,ij} \right), \label{eq:flow_equaitons_coor-1}\\
        \frac{d\bar s_{\lambda,k}}{d\lambda}
        =&\ -2G^{(2)}_{\lambda,ki}R_{ij}\bar s_{\lambda,j} - R_{ij}G^{(3)}_{\lambda,ijk}, \label{eq:flow_equaitons_coor-2}\\
        \frac{d G^{(2)}_{\lambda,mn}}{d\lambda}
        =&\ -2G^{(2)}_{\lambda,mi}R_{ij}G^{(2)}_{\lambda,jn} - R_{ij}G^{(4)}_{\lambda,ijmn} 
            - 2G^{(3)}_{\lambda,mn\ell}\left[\left(G^{(2)}_\lambda\right)^{-1}\right]_{\ell r}
                G^{(2)}_{\lambda,ri}R_{ij}\bar s_{\lambda,j} ,\label{eq:flow_equaitons_coor-3}\\
                \vdots \;&\notag
    \end{align}
\end{subequations}
Here \(i,j,k,\ell,m,n,r\) denote composite indices combining a quasi-spin component and an imaginary-time argument, and the dots denote that there is an infinite hierarchy of flow equations, one for each $n$-point connected correlator, $dG^{(n)}_{\lambda,i_1\cdots i_n}/d\lambda$. In the energy flow, the finite-temperature contraction is formed first, after which the limit $\beta\to\infty$ is taken. The zero-temperature forms of the one- and two-point flow equations are obtained by taking the same $\beta\to\infty$ limit. The detailed derivation of these flow equations is given in App.~\ref{app:flow_equation}.

In practice, we truncate the infinite hierarchy of Eqs.~\eqref{eq:flow_equaitons_coor} as described in the next subsection, and solve this hierarchy in Matsubara-frequency space. For the static expansion point considered here, the Hamiltonian and source are independent of imaginary time, and the connected correlators are invariant under a common shift of all imaginary times. For a translation-invariant \(n\)-point correlator, we define the reduced Matsubara transform by choosing the last time argument as the reference:
\begin{subequations}\label{eq:Lipkin_reduced_Matsubara_transform}
\begin{align}
    \tilde G^{(n)}_{\lambda,a_1\cdots a_n} (\omega_1,\ldots,\omega_n) 
    & =
    \int_0^\beta d\tau_1\cdots d\tau_{n-1}\, e^{i\sum_{r=1}^{n-1}\omega_r\tau_r} 
    G^{(n)}_{\lambda,a_1\cdots a_n} (\tau_1,\ldots,\tau_{n-1},0),
    \label{eq:Lipkin_reduced_Matsubara_forward}
    \\
    G^{(n)}_{\lambda,a_1\cdots a_n}(\tau_1,\ldots,\tau_n)
    & =
    \frac{1}{\beta^{n-1}} \sum_{\omega_1,\ldots,\omega_{n-1}} e^{-i\sum_{r=1}^{n-1}\omega_r(\tau_r-\tau_n)}
    \tilde G^{(n)}_{\lambda,a_1\cdots a_n} (\omega_1,\ldots,\omega_n),
    \label{eq:Lipkin_reduced_Matsubara_inverse}
\end{align}
\end{subequations}
where frequency conservation fixes \(\omega_n=-\sum_{r=1}^{n-1}\omega_r\). At finite temperature, each \(\omega_r=2\pi k_r/\beta\), with \(k_r\in\mathbb Z\), is a bosonic Matsubara-frequency label. In the zero-temperature limit,
\begin{equation}\label{eq:T0limit}
    \frac{1}{\beta}\sum_\omega \xrightarrow{\beta\to\infty}
    \int_\omega \equiv \int_{-\infty}^{\infty}\frac{d\omega}{2\pi}.
\end{equation}
Applying this convention to the hierarchy gives
\begin{subequations}\label{eq:Lipkin_frequency_flows}
\begin{align}
    \frac{dE_\lambda}{d\lambda}
    =&\ VQ_{ab} \left[ \bar s_{\lambda,a}\bar s_{\lambda,b} 
        + \int_\omega e^{i\omega\eta} \tilde G^{(2)}_{\lambda,ab}(\omega,-\omega) \right], \label{eq:Lipkin_frequency_flow_0} \\
    \frac{d\bar s_{\lambda,c}}{d\lambda}
    =&\ -2V \tilde G^{(2)}_{\lambda,ca}(0,0) Q_{ab}\bar s_{\lambda,b} 
        - VQ_{ab}\int_\omega e^{i\omega\eta} \tilde G^{(3)}_{\lambda,abc}(\omega,-\omega,0), \label{eq:Lipkin_frequency_flow_1} \\
    \frac{d}{d\lambda} \tilde G^{(2)}_{\lambda,cd}(\Omega,-\Omega)
    =&\ -2V \tilde G^{(2)}_{\lambda,ca}(\Omega,-\Omega) Q_{ab} \tilde G^{(2)}_{\lambda,bd}(\Omega,-\Omega) 
        - 2V \tilde G^{(3)}_{\lambda,cda}(\Omega,-\Omega,0) Q_{ab}\bar s_{\lambda,b} \nonumber\\
     &\ - VQ_{ab}\int_\omega e^{i\omega\eta}\tilde G^{(4)}_{\lambda,abcd}(\omega,-\omega,\Omega,-\Omega).
        \label{eq:Lipkin_frequency_flow_2}\\
        \vdots \;&\notag
\end{align}
\end{subequations}
Here \(a,b,c,d\in\{x,y,z\}\) denote quasi-spin components, \(\omega\) is the internal integration frequency, and \(\Omega\) is the external frequency of the two-point flow. The symbol $\eta=0^+$ implements the equal-time point-splitting prescription. All quantities in Eq.~\eqref{eq:Lipkin_frequency_flows} are understood as their $\beta\to\infty$ limits. The detailed derivation of these flow equations in Matsubara-frequency space is given in App.~\ref{app:Matsubara}.

\subsection{Truncation schemes}

Equations~\eqref{eq:Lipkin_frequency_flows} are formally exact, but their solution requires a prescription for the evolution of the higher-order connected correlators $\tilde G_\lambda^{(n)}$ as the interaction strength is slowly turned on. For demonstrative purposes, we truncate the flow equations at the level of the two-point connected correlator and consider three prescriptions for treating the unknown flows of $\tilde G_\lambda^{(3)}$ and $\tilde G_\lambda^{(4)}$, which are summarized in Table~\ref{tab:Lipkin_truncation_schemes}. It is worth noting that including the flow equations of higher-order connected correlators, represented by the dots in the formally exact Eqs.~\eqref{eq:Lipkin_frequency_flows}, provides a route to systematically improving the predictive accuracy of the FRG-DMFT. However, a suitable truncation scheme for just the two-point flow equations is often sufficient for practical calculations \cite{2026-WangSB-arXiv}.

\begin{table}[!t]
    \centering
    \caption{Truncation schemes for the FRG-DMFT flow. All closures integrate the same flow equations for $E_\lambda$, $\bar{\bm s}_\lambda$, and $\tilde{G}^{(2)}_\lambda$, but differ in how the higher connected correlators are supplied. In the MaxEnt closure, the frequency dependence of the higher correlators is specified by the profile ansatz discussed in the main text.}
    \label{tab:Lipkin_truncation_schemes}
    \renewcommand{\arraystretch}{1.25}
    \begin{tabular}{@{}lc@{}}
        \toprule
        Closure & \parbox[t]{0.66\columnwidth}{Prescription for $\tilde{G}^{(3)}_\lambda$ and $\tilde{G}^{(4)}_\lambda$} \\
        \midrule
        Minimal & \parbox[t]{0.66\columnwidth}{ $\tilde{G}^{(3)}_\lambda=0$,\qquad $\tilde{G}^{(4)}_\lambda=0$} \\[1mm]
        Frozen  & \parbox[t]{0.66\columnwidth}{ $\tilde{G}^{(3)}_\lambda=\tilde{G}^{(3)}_0$,\qquad 
            $\tilde{G}^{(4)}_\lambda=\tilde{G}^{(4)}_0$}\\[1mm]
        MaxEnt  & 
            $\bigl( \bar{\bm s}_\lambda, \operatorname{Re}G^{(2)}_{\lambda}(0,0^+) \bigr)
            \longrightarrow \hat{\rho}_{\rm ME}(\lambda)
            \longrightarrow \bigl(G^{(3)}_{{\rm ME}},G^{(4)}_{{\rm ME}}\bigr)$ \\
        \bottomrule
    \end{tabular}
\end{table}

\begin{itemize}
    \item Scheme I (\emph{minimal closure}): the simplest approximation is to completely ignore the higher-order connected correlators along the flow, setting
    \begin{equation}
        \tilde G^{(3)}_\lambda=0,\qquad \tilde G^{(4)}_\lambda=0.
    \end{equation}
    Then Eqs.~\eqref{eq:Lipkin_frequency_flows} reduce to a simple closed system
    \begin{subequations}\label{eq:Lipkin_minimal_frequency_flows}
    \begin{align}
        \frac{dE_\lambda}{d\lambda}  
        =&\ VQ_{ab} \left[ \bar s_{\lambda, a} \bar s_{\lambda, b}
            + \int_\omega e^{i\omega\eta} \tilde G^{(2)}_{\lambda,ab}(\omega,-\omega) \right],  \\
        \frac{d\bar s_{\lambda, c}}{d\lambda}
        =&\ -2V\tilde G^{(2)}_{\lambda,ca}(0,0)Q_{ab} \bar s_{\lambda, b}, \\
        \frac{d}{d\lambda} \tilde G^{(2)}_{\lambda,cd}(\Omega,-\Omega)
        =&\ -2V \tilde G^{(2)}_{\lambda,ca}(\Omega,-\Omega) Q_{ab} \tilde G^{(2)}_{\lambda,bd}(\Omega,-\Omega). 
            \label{eq:Lipkin_minimal_frequency_G2}
    \end{align}
    \end{subequations}
    The flow equations for the density and the two-point correlator admit analytic solutions, giving
    \begin{subequations}
        \begin{align}
            \bar{s}_{\lambda,x} =&\ \bar{s}_{\lambda,y} = 0,\qquad \bar{s}_{\lambda,z} = -j, \label{eq:mini-1}\\[6pt]
            \tilde G^{(2)}_{\lambda,xz} =&\ \tilde G^{(2)}_{\lambda,zx} 
                = \tilde G^{(2)}_{\lambda,yz} = \tilde G^{(2)}_{\lambda,zy} 
                = \tilde{G}^{(2)}_{\lambda,zz} = 0, \label{eq:mini-2} \\[6pt]
            \begin{pmatrix}
                \tilde G^{(2)}_{\lambda,xx} & \tilde G^{(2)}_{\lambda,xy} \\
                \tilde G^{(2)}_{\lambda,yx} & \tilde G^{(2)}_{\lambda,yy}
            \end{pmatrix}
            =&\ \frac{j}{\varepsilon^2+\omega^2-(2\lambda Vj)^2}
                \begin{pmatrix}
                    \varepsilon-2\lambda Vj & \omega\\
                    -\omega & \varepsilon+2\lambda Vj
                \end{pmatrix}.  \label{eq:mini-3}
        \end{align}
    \end{subequations}
    Note that Eq.~\eqref{eq:mini-3} first develops a pole at $\omega=0$ when $\lambda=\varepsilon/(2jV)=1/\chi$. For $\chi<1$ in the normal phase, this pole lies beyond the flow interval $0\leq\lambda\leq1$, and the solution remains nonsingular.

    \item Scheme II (\emph{frozen closure}): another simple approximation is to hold the full frequency-dependent three- and four-point connected correlators fixed at their initial values throughout the flow,
    \begin{equation}
        \tilde G^{(3)}_\lambda = \tilde G^{(3)}_0,  \qquad \tilde G^{(4)}_\lambda = \tilde G^{(4)}_0.
    \end{equation}
    The flow equations \eqref{eq:Lipkin_frequency_flows} now become
    \begin{subequations}\label{eq:Lipkin_frozen_frequency_flows}
    \begin{align}
        \frac{dE_\lambda}{d\lambda}
        =&\ VQ_{ab} \left[ \bar s_{\lambda,a}\bar s_{\lambda,b} 
            + \int_\omega e^{i\omega\eta} \tilde G^{(2)}_{\lambda,ab}(\omega,-\omega) \right], \\
        \frac{d\bar s_{\lambda,c}}{d\lambda}
        =&\ -2V \tilde G^{(2)}_{\lambda,ca}(0,0) Q_{ab}\bar s_{\lambda,b} 
            - VQ_{ab}\int_\omega e^{i\omega\eta} \tilde G^{(3)}_{0,abc}(\omega,-\omega,0), \\
        \frac{d}{d\lambda} \tilde G^{(2)}_{\lambda,cd}(\Omega,-\Omega)
        =&\ -2V \tilde G^{(2)}_{\lambda,ca}(\Omega,-\Omega) Q_{ab} \tilde G^{(2)}_{\lambda,bd}(\Omega,-\Omega)
            - 2V \tilde G^{(3)}_{0,cda}(\Omega,-\Omega,0) Q_{ab}\bar s_{\lambda,b} \nonumber \\
         &\ - VQ_{ab}\int_\omega e^{i\omega\eta}\tilde G^{(4)}_{0,abcd}(\omega,-\omega,\Omega,-\Omega).
    \end{align}
    \end{subequations}

    \item Scheme III (\emph{maximum-entropy (MaxEnt) closure}): this approach uses lower-order density correlators to determine a statistically consistent form of unknown higher-order density correlators. The lower-order correlators are used as constraints during entropy maximization for building an effective density matrix, then higher-order density correlators are determined from this density matrix. Based on the same principle, a maximum-entropy closure has been shown to reproduce the exact thermodynamic quantities of the single-site Bose--Hubbard model~\cite{2026-WangSB-arXiv}, whose density correlators have trivial frequency dependence.

    In the Lipkin model, the two-point correlator depends on Matsubara frequency. Requiring the reconstructed density matrix to reproduce the correlator at all frequencies would be equivalent to reproducing its full dependence on relative imaginary time. For a finite many-body system, this information encodes excitation energies and transition amplitudes. Obtaining it at every flow step would require essentially the same spectral information as solving the corresponding many-body problem for $\hat H_\lambda$, which is inconsistent with the purpose of an economical FRG closure.

    We therefore adopt a practical compromise. At each flow step, the frequency-resolved two-point correlator is integrated over frequency to form an equal-time covariance. The MaxEnt density matrix is determined by requiring it to reproduce the evolved one-point density and this equal-time covariance. Equal-time higher-order correlators are then computed from the reconstructed density matrix, while their external frequency dependence is supplied separately through the frequency-profile ansatz introduced below.

    We first describe the density-matrix reconstruction. At each flow step, the information available from the frequency flow is
    \begin{equation}\label{eq:maxent_inputs}
        \bar s_{\lambda,a}, \qquad
        \Gtwo_{\lambda,ab} \equiv \Gtwo_{\lambda,ab}(0,0^+)
        = \left\langle \mathcal T_\tau\, \delta\hat J_a(0)\, \delta\hat J_b(0^+) \right\rangle_{\lambda, \bm h_\lambda^{\rm sup}}, 
    \end{equation}
    with $\delta\hat J_a \equiv \hat J_a-\bar s_{\lambda,a}$. Because the quasi-spin components do not generally commute, the ordered equal-time correlator obtained from the frequency flow need not be real and symmetric. Since the MaxEnt constraints are imposed through Hermitian operators, we retain its real symmetric part as the independent covariance input.

    \begin{equation}\label{eq:real_covariance}
    \begin{aligned}
        \Real \Gtwo_{\lambda,ab}
        &= \frac{1}{2}
        \left\langle
            \{\hat J_a-\bar s_{\lambda,a},
              \hat J_b-\bar s_{\lambda,b}\}
        \right\rangle_\lambda \\
        &= \Real G^{(2)}_{\lambda,ab}(0,0^+) \\
        &= \Real \lim_{\eta\to0^+}
        \int_{-\infty}^{\infty}\frac{d\omega}{2\pi}\,
        e^{i\omega\eta}
        \tilde G^{(2)}_{\lambda,ab}(\omega,-\omega).
    \end{aligned}
    \end{equation}
    The MaxEnt density matrix is obtained by maximizing the von Neumann entropy
    \begin{equation}\label{meq-0716-3}
        S_{\rm vN}[\hat\rho_\lambda]=-\Tr_j(\hat\rho_\lambda\ln\hat\rho_\lambda)
    \end{equation}
    subject to the following constraints encoding the information retained in the MaxEnt construction
    \begin{subequations}\label{eq:Lipkin_ME_constraints}
    \begin{align}
        \Tr_j\hat\rho_\lambda=&\ 1,\\
        \Tr_j(\hat\rho_\lambda\hat J_a)=&\ \bar s_{\lambda,a},\\
        \Tr_j\left[ \hat\rho_\lambda\frac{1}{2} \{\hat J_a,\hat J_b\} \right]
        =&\ \Real G^{(2)}_{\lambda,ab}+\bar s_{\lambda,a}\bar s_{\lambda,b}, \qquad a\le b \label{meq-0708-2}.
    \end{align}
    \end{subequations}
    Here $\Tr_j$ denotes the trace over the irreducible fixed-$j$ sector $\mathcal H_j=\operatorname{span}\{|j,m\rangle:m=-j,\ldots,j\}$. Employing the Lagrange-multiplier method, the normalized MaxEnt density matrix and its partition function are defined by
    \begin{subequations}\label{eq:Lipkin_ME_density_matrix}
    \begin{align}
        \hat\rho_{\rm ME}(\lambda)
        &= \frac{1}{Z_{\rm ME}(\lambda)} \exp\left[ -u_a\hat J_a -\sum_{a\le b} w_{ab}\frac{1}{2} \{\hat J_a,\hat J_b\} \right],\\
        Z_{\rm ME}(\lambda)
        &= \Tr_j \exp\left[ -u_a\hat J_a -\sum_{a\le b} w_{ab}\frac{1}{2} \{\hat J_a,\hat J_b\} \right].
    \end{align}
    \end{subequations}
    The Lagrange multipliers $u_a$ and $w_{ab}$ in Eqs.~\eqref{eq:Lipkin_ME_density_matrix} are real and are determined by
    \begin{subequations}
    \label{eq:maxent_constraints}
    \begin{align}
        -\frac{\partial\ln Z_{\rm ME}}{\partial u_a} &=\bar s_{\lambda,a},\\
        -\frac{\partial\ln Z_{\rm ME}}{\partial w_{ab}} &= \Real \Gtwo_{\lambda,ab} 
            +\bar s_{\lambda,a}\bar s_{\lambda,b}, \qquad a\leq b.
    \end{align}
    \end{subequations}

    The MaxEnt density matrix first generates the ordered equal-time moments
    \begin{equation}\label{eq:Lipkin_ME_moment}
        M^{(n)}_{{\rm ME};a_1\cdots a_n}
        \equiv \Tr_j\!\left( \hat\rho_{\rm ME} \hat J_{a_1}\cdots\hat J_{a_n} \right).
    \end{equation}
    These are full moments, so the corresponding connected cumulants are obtained by subtracting all disconnected products of lower-order moments. For $n=3,4$, this gives
    \begin{subequations}\label{eq:Lipkin_ME_connected_cumulants}
    \begin{align}
        G^{(3)}_{{\rm ME};abc}
        &=
        M^{(3)}_{{\rm ME};abc}
        -\bar s_{\lambda,a}M^{(2)}_{{\rm ME};bc}
        -\bar s_{\lambda,b}M^{(2)}_{{\rm ME};ac}
        -\bar s_{\lambda,c}M^{(2)}_{{\rm ME};ab}
        +2\bar s_{\lambda,a}\bar s_{\lambda,b}\bar s_{\lambda,c}, \\
        G^{(4)}_{{\rm ME};abcd}
        &=
        M^{(4)}_{{\rm ME};abcd}
        -\bar s_{\lambda,a}M^{(3)}_{{\rm ME};bcd}
        -\bar s_{\lambda,b}M^{(3)}_{{\rm ME};acd}
        -\bar s_{\lambda,c}M^{(3)}_{{\rm ME};abd}
        -\bar s_{\lambda,d}M^{(3)}_{{\rm ME};abc}
        \nonumber\\
        &\quad
        -M^{(2)}_{{\rm ME};ab}M^{(2)}_{{\rm ME};cd}
        -M^{(2)}_{{\rm ME};ac}M^{(2)}_{{\rm ME};bd}
        -M^{(2)}_{{\rm ME};ad}M^{(2)}_{{\rm ME};bc}
        \nonumber\\
        &\quad
        +2\bar s_{\lambda,a}\bar s_{\lambda,b}M^{(2)}_{{\rm ME};cd}
        +2\bar s_{\lambda,a}\bar s_{\lambda,c}M^{(2)}_{{\rm ME};bd}
        +2\bar s_{\lambda,a}\bar s_{\lambda,d}M^{(2)}_{{\rm ME};bc}
        \nonumber\\
        &\quad
        +2\bar s_{\lambda,b}\bar s_{\lambda,c}M^{(2)}_{{\rm ME};ad}
        +2\bar s_{\lambda,b}\bar s_{\lambda,d}M^{(2)}_{{\rm ME};ac}
        +2\bar s_{\lambda,c}\bar s_{\lambda,d}M^{(2)}_{{\rm ME};ab}
        \nonumber\\
        &\quad
        -6\bar s_{\lambda,a}\bar s_{\lambda,b}
        \bar s_{\lambda,c}\bar s_{\lambda,d}.
    \end{align}
    \end{subequations}

    In the one-point flow \eqref{eq:Lipkin_frequency_flow_1}, the three-point correlator enters through an internal-frequency integral. This integral fixes one relative time, but leaves the time associated with the zero external frequency integrated. It is therefore a static projection, instead of the fully equal-time three-point cumulant. We approximate this projected quantity using the equal-time MaxEnt cumulant, with \(1/\varepsilon\) supplying the reference imaginary-time scale:
    \begin{equation}\label{eq:Lipkin_ME_density_replacement}
    \begin{split}
        Q_{ab} \int_\omega e^{i\omega\eta}
        \tilde G^{(3)}_{\lambda,abc}(\omega,-\omega,0)
        &\approx \frac{1}{\varepsilon} Q_{ab}G^{(3)}_{{\rm ME};abc}.
    \end{split}
    \end{equation}
    In contrast, the two-point flow \eqref{eq:Lipkin_frequency_flow_2} contains two higher-order cumulant structures with an external frequency: the three-point term \(\tilde G^{(3)}_{\lambda,cda}(\Omega,-\Omega,0)\) and the four-point term \(Q_{ab}\int_\omega e^{i\omega\eta}\tilde G^{(4)}_{\lambda,abcd}(\omega,-\omega,\Omega,-\Omega)\).  The equal-time MaxEnt reconstruction fixes only the integrated amplitudes \(G^{(3)}_{{\rm ME};cda}\) and \(G^{(4)}_{{\rm ME};abcd}\), not their \(\Omega\)-dependence.  Therefore these two terms require an additional frequency-profile ansatz.

    The frequency profile can be assigned using the \(\lambda\)-dependent two-point function. For a diagonal channel, we extract the normalized profile from the currently evolved two-point function as
    \begin{equation}\label{eq:Lipkin_ME_G2_profile_def}
        \tilde P^{(2)}_{\lambda,aa}(\Omega)
        = \frac{\Real \tilde G^{(2)}_{\lambda,aa}(\Omega,-\Omega)}
            {\displaystyle \int_{\Omega'}\Real\tilde G^{(2)}_{\lambda,aa}(\Omega',-\Omega')},
        \qquad
        \int_\Omega \tilde P^{(2)}_{\lambda,aa}(\Omega)=1, \qquad a = x,y,z,
    \end{equation}
    when the denominator is nonzero. For an off-diagonal channel, we use the arithmetic mean of the two corresponding diagonal profiles
    \begin{equation}
        \tilde P^{(2)}_{\lambda,cd}(\Omega)
        = \frac{1}{2}\left[ \tilde P^{(2)}_{\lambda,cc}(\Omega) + \tilde P^{(2)}_{\lambda,dd}(\Omega) \right],\qquad c\ne d .
    \end{equation}
    The practical MaxEnt flow is obtained by the replacements
    \begin{subequations}\label{eq:Lipkin_ME_G2lambda_replacement}
    \begin{align}
        \tilde G^{(3)}_{\lambda,cda}(\Omega,-\Omega,0)
        &\approx \frac{1}{\varepsilon} \tilde P^{(2)}_{\lambda,cd}(\Omega)G^{(3)}_{{\rm ME};cda},  
          \label{eq:Lipkin_ME_G2lambda_replacement-a} \\
        Q_{ab} \int_\omega e^{i\omega\eta} \tilde G^{(4)}_{\lambda,abcd}(\omega,-\omega,\Omega,-\Omega)
        &\approx \frac{1}{\varepsilon} \tilde P^{(2)}_{\lambda,cd}(\Omega)Q_{ab}G^{(4)}_{{\rm ME};abcd}. 
          \label{eq:Lipkin_ME_G2lambda_replacement-b}
    \end{align}
    \end{subequations}
    We refer to the construction defined by Eqs.~\eqref{eq:Lipkin_ME_density_replacement}, \eqref{eq:Lipkin_ME_G2lambda_replacement-a}, and \eqref{eq:Lipkin_ME_G2lambda_replacement-b} as the $G^{(2)}_\lambda$ profile and use it by default unless otherwise specified.
\end{itemize}

Solving Eqs.~\eqref{eq:Lipkin_frequency_flows} requires both a closure scheme and initial conditions. For all three closures, the RG flow starts at $\lambda=0$ from the noninteracting reference Hamiltonian $\hat H_0=\varepsilon\hat J_z$. Its ground state in the fixed-$j$ sector is $|j,-j\rangle$, giving
\begin{equation}\label{eq:main_initial_conditions}
    E_{\lambda=0}=-\varepsilon j,\qquad \bar{\bm s}_0=(0,0,-j),\qquad
    \tilde G^{(2)}_{0,ab}(\omega,-\omega)
    =\frac{j}{\varepsilon^2+\omega^2}
    \begin{pmatrix}
        \varepsilon & \omega & 0\\
        -\omega & \varepsilon & 0\\
        0 & 0 & 0
    \end{pmatrix}_{ab},
\end{equation}
where the matrix indices are ordered as $(x,y,z)$. The higher-order free kernels required by the frozen closure and the alternative MaxEnt profile are also evaluated analytically at zero temperature. The derivations of these initial conditions and free kernels are given in Appendix~\ref{app:IniCon}.

\end{widetext}

\subsection{Representability constraints}

In 1RDMFT, the basic variable must be ensemble $N$-representable. Since FRG-DMFT evolves collective contractions of the 1RDM, the corresponding representability conditions provide necessary physical constraints on the flow. For the Lipkin model, the collective level-space 1RDM along the physical no-source trajectory at flow parameter $\lambda$ is
\begin{equation}\label{eq:D1lambda}
    \mathcal D^{(1)}_\lambda
    =
    \frac{N}{2}\mathbb I
    +\bar s_{\lambda,x}\sigma_x
    -\bar s_{\lambda,y}\sigma_y
    +\bar s_{\lambda,z}\sigma_z .
\end{equation}
We examine the following constraints:
\begin{itemize}
    \item \emph{Hermiticity.} The matrix \(\mathcal D^{(1)}_\lambda\) is Hermitian if and only if the flowed quasi-spin components are real:
    \begin{equation}
        \bar s_{\lambda,a}\in\mathbb R,\qquad a=x,y,z .
    \end{equation}
    
    \item \emph{Normalization.} Since the Pauli matrices are traceless, the parametrization \eqref{eq:D1lambda} automatically ensures
    \begin{equation}
        \tr\,\mathcal D^{(1)}_\lambda=N .
    \end{equation}
    
    \item \emph{Positive semidefiniteness.}  The eigenvalues of \(\mathcal D^{(1)}_\lambda\) are
    \begin{equation}
        n_{\lambda,\pm} = \frac{N}{2}\pm |\bar{\bm s}_\lambda| = j\pm |\bar{\bm s}_\lambda| .
    \end{equation}
    Thus the collective 1RDM is positive semidefinite if and only if 
    \begin{equation}
        |\bar{\bm s}_\lambda|\leq j .
    \end{equation}
\end{itemize}

In a formally exact FRG-DMFT flow, these constraints are automatically satisfied.  For each \(\lambda\), there is a physical Hamiltonian \(\hat H_\lambda\) and hence a physical $N$-particle density matrix \(\hat\rho^{(N)}_\lambda\). The effective-action flow is simply a differential way of computing the same expectation values generated by \(\hat\rho^{(N)}_\lambda\). Therefore, the induced \(\mathcal D^{(1)}_\lambda\), equivalently \(\langle\hat\rho\rangle_\lambda\), remains ensemble \(N\)-representable at every scale along the exact RG flow. However, a practical closure of the flow hierarchy need not always satisfy these constraints, so the three checks above should still be monitored.

A more stringent diagnostic uses the fact that the Lipkin calculation in particular is restricted to a fixed maximal quasi-spin sector \(j=N/2\). Therefore, the expectation value of the Casimir operator is fixed
\begin{equation}\label{eq:exact_casimir}
    \langle\hat{\bm J}^{\,2}\rangle_\lambda
    =|\bar{\bm s}_\lambda|^2
    +\sum_a G^{(2)}_{\lambda,aa}(0,0^+)
    =j(j+1).
\end{equation}
We quantify its violation by
\begin{equation}\label{eq:Lipkin_FRGDMFT_Casimir_diagnostic_def}
    \Delta_{\rm C}(\lambda)
    \equiv
    \frac{|\bar{\bm s}_\lambda|^2
    +\sum_a G^{(2)}_{\lambda,aa}(0,0^+)-j(j+1)}
    {j(j+1)}
\end{equation}
to test whether the flowed one-body data and equal-time two-point fluctuations can simultaneously come from a density matrix living in the fixed-\(j\) Hilbert space.

\section{Numerical details}
\label{sec:NumDet}

We set $\varepsilon=1$ in the numerical calculations and integrate the zero-temperature flow using the fourth-order Runge--Kutta
method. All calculations use $N_\lambda=401$ uniformly spaced points on $\lambda\in[0,1]$ and $N_\omega=6001$ uniformly spaced frequencies on $[-\Omega_{\max},\Omega_{\max}]$, with $\Omega_{\max}=300\varepsilon$ and $\Delta\omega=0.1\varepsilon$. Frequency integrals are evaluated using the trapezoidal rule. The exact diagonalization reference is obtained by diagonalizing the Hamiltonian in the fixed-$j$ sector and requires no frequency discretization.

The Lagrange multipliers in Eqs.~\eqref{eq:Lipkin_ME_density_matrix} within the \emph{MaxEnt closure} are obtained by solving the nonlinear moment-matching equations through least-squares minimization. Starting from an initial guess for the Lagrange multipliers, the solver repeatedly evaluates the mismatch between the reconstructed and target moments and adjusts the multipliers to reduce it. The stopping tolerances are set to \(10^{-10}\), and each run is limited to 1000 evaluations of this mismatch. All frequency profiles are normalized on the mesh grid.

The frequency-profile construction in Eq.~\eqref{eq:Lipkin_ME_G2_profile_def} requires division by the diagonal equal-time covariance, $C_{\lambda,a}\equiv \operatorname{Re}G^{(2)}_{\lambda,aa}(0,0^+)$. If $C_{\lambda,a}\leq10^{-12}$, or if the resulting profile cannot be normalized, we use a normalized Lorentzian as a fallback:
\begin{equation}
    \tilde P^{(2)}_{\lambda,aa}(\Omega)
    = \frac{1}{\mathcal N_\lambda} \frac{2\Delta_\lambda}{\Omega^2+ \Delta^2_\lambda},
      \quad
    \mathcal N_\lambda
    = \int_\Omega \frac{2\Delta_\lambda} {\Omega^2+\Delta^2_\lambda}.
\end{equation}
Here the normalization is evaluated on the numerical frequency grid. The common fallback width is estimated from the transverse channels,
\begin{equation}
    \Delta_{\lambda,a}
    = \frac{2C_{\lambda,a}}{\operatorname{Re}\tilde G^{(2)}_{\lambda,aa}(0,0)}, \qquad a=x,y.
\end{equation}
This ratio gives the pole energy for a single-pole two-point function. We choose $\Delta_\lambda$ as the median of the valid positive transverse estimates and restrict it to $[10^{-4},50]\varepsilon$ as a numerical safeguard. If only one estimate is valid, it is used, and if neither is valid, we set $\Delta_\lambda=\varepsilon$.

\section{Results and discussion}
\label{sec:results}

\begin{figure*}[!htbp]
    \centering
    \includegraphics[width=0.96\textwidth]{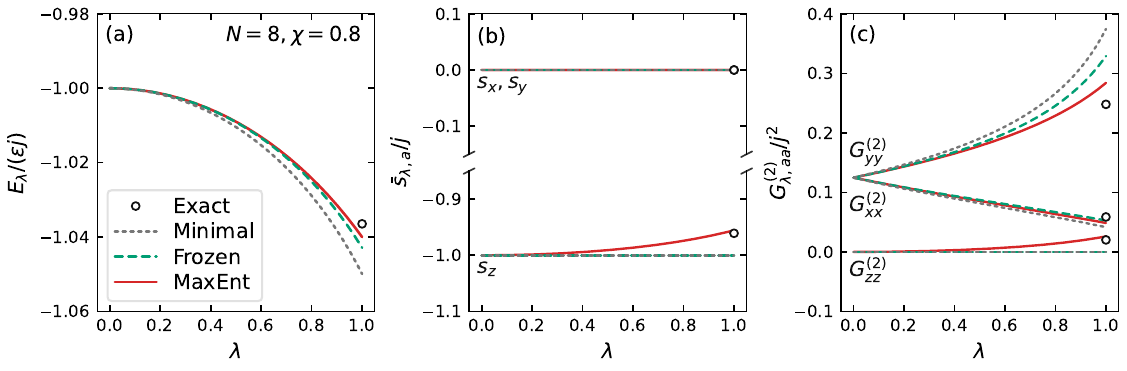}
    \caption{FRG-DMFT flows obtained with the \emph{minimal} (gray dotted), \emph{frozen} (green dashed), and \emph{MaxEnt} (red solid) closures for $N=8$ and $\chi=0.8$. The panels show (a) the ground-state energy, (b) the quasi-spin densities, and (c) the diagonal equal-time connected two-point correlators. Black open circles denote the exact diagonalization values at the physical endpoint $\lambda=1$.}
    \label{fig:three_closure_flow}
\end{figure*}

We first compare the three closures along the RG flow in Fig.~\ref{fig:three_closure_flow}, at $N=8$ and $\chi=0.8$. The \emph{minimal closure} (gray dotted line) underestimates the endpoint energy and leaves $\bar s_x=\bar s_y=0$ and $\bar s_z/j=-1$, as follows from Eq.~\eqref{eq:mini-1}. In its transverse diagonal equal-time connected two-point correlators, $\Gtwo_{xx}/j^2$ is suppressed while $\Gtwo_{yy}/j^2$ is enhanced at the endpoint. This is the expected qualitative response to $V(\hat J_x^2-\hat J_y^2)$. The vanishing longitudinal fluctuation $\Gtwo_{zz}$, which follows from Eq.~\eqref{eq:mini-2}, disagrees with exact diagonalization because the interacting ground state contains several $m$ components and therefore has a finite $J_z$ variance.

The \emph{frozen closure} (green dashed line) retains the free three- and four-point cumulants in the feedback terms. The contraction entering the one-point flow vanishes, $Q_{ab}\int_\omega e^{i\omega\eta} \tilde G^{(3)}_{0,abc}(\omega,-\omega,0)=0$, so $\bar s_z$ remains at its initial value, as in the \emph{minimal closure}. The evolving transverse correlators $\Gtwo_{xx}$ and $\Gtwo_{yy}$ are closer to the exact results. Consequently, the ground-state energy obtained with this closure is more accurate than that of the \emph{minimal closure}. Nevertheless, the initially vanishing longitudinal fluctuation $\Gtwo_{zz}$ is still not generated.

The \emph{MaxEnt closure} (red line) updates the higher-order equal-time cumulants using the density matrix reconstructed at each flow step. As established above, particle-hole parity makes $\hat J_x$ and $\hat J_y$ odd, so the symmetry-preserving solutions have $\bar s_x=\bar s_y=0$ throughout the flow. The parity-even transverse fluctuations $\Gtwo_{xx}$ and $\Gtwo_{yy}$ remain finite, and the description of $\Gtwo_{xx}$ is improved relative to the \emph{frozen closure}. Most importantly, the \emph{MaxEnt closure} yields a flowing longitudinal density $\bar s_z$, generates a finite $\Gtwo_{zz}$, and improves the joint description of the density and fluctuations relative to the other two closures.

\begin{figure}[t]
    \centering
    \includegraphics[width=0.9\columnwidth]{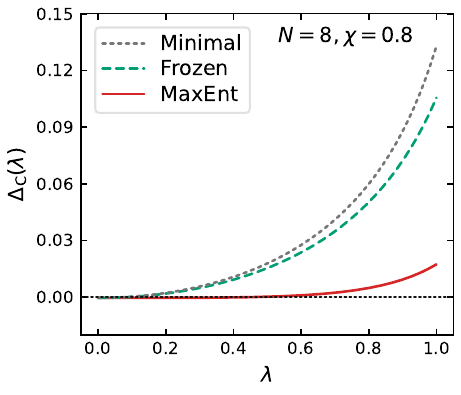}
    \caption{Fixed-$j$ Casimir diagnostic for the minimal (gray dotted), frozen (green dashed), and MaxEnt (red solid) closures at $N=8$ and $\chi=0.8$. The plotted quantity is $\Delta_{\rm C}$ defined in Eq.~\eqref{eq:Lipkin_FRGDMFT_Casimir_diagnostic_def}.}
    \label{Fig4-Lipkin}
\end{figure}

The fixed-$j$ Casimir relation Eq.~\eqref{eq:exact_casimir} provides a necessary consistency condition on the simultaneously evolved one- and two-point data. Figure~\ref{Fig4-Lipkin} shows that the \emph{minimal} and \emph{frozen closures} develop an increasingly large violation of this constraint along the RG flow. This indicates that their evolved density and fluctuation variables no longer remain compatible with a single state in the fixed-$j$ quasi-spin Hilbert space. The \emph{MaxEnt closure} exhibits the smallest violation among the three schemes, with $\Delta_{\rm C}(1)=1.736\times10^{-2}$ at the physical endpoint $\lambda=1$. Its auxiliary density matrix $\hat\rho_{\rm ME}(\lambda)$ is constructed in the fixed-$j$ Hilbert space, where $\hat{\bm J}^2=j(j+1)\mathbf{1}$, so the one- and two-point moments evaluated consistently from this density matrix as in Eq.~\eqref{eq:Lipkin_ME_moment} satisfy the Casimir identity exactly. However, the Casimir diagnostic Eq.~\eqref{eq:Lipkin_FRGDMFT_Casimir_diagnostic_def} is evaluated using the one- and two-point variables built along a truncated flow, which need not preserve this identity and may not be exactly reproduced by the MaxEnt reconstruction. Physically, the MaxEnt closure yields the smallest Casimir violation among the three schemes, but the approximate closure of the flow hierarchy and the assumed frequency profile do not preserve the fixed-\(j\) constraint exactly.

\begin{figure*}[!t]
    \centering
    \includegraphics[width=0.9\textwidth]{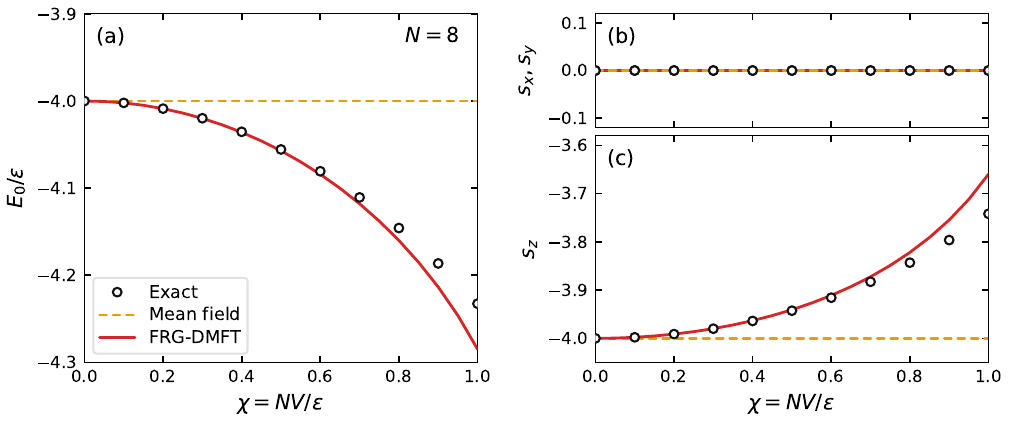}
    \caption{Benchmark of the normal-phase endpoint obtained from FRG-DMFT at $N=8$. (a) Ground-state energy $E_0/\varepsilon$, (b) transverse quasi-spin density $s_x, s_y$, and (c) longitudinal quasi-spin density $s_z$ versus dimensionless interaction strength $\chi=NV/\varepsilon$. FRG-DMFT with the \emph{MaxEnt closure} and default $G^{(2)}_\lambda$ frequency profile (red solid line) is compared with exact diagonalization (black open circles) and mean-field calculations (orange dashed line).}
    \label{Fig5-Lipkin}
\end{figure*}

To assess the sensitivity of the flow to the assumed frequency dependence of the higher-order correlators, we tested several alternative profile constructions. Replacing the four-point profile in Eq.~\eqref{eq:Lipkin_ME_G2lambda_replacement-b} by the corresponding free-theory profile, while retaining the running two-point profile $\tilde P^{(2)}_\lambda$ for the three-point contribution, changes the endpoints of the flowed thermodynamic quantities only marginally. A Lorentzian frequency profile whose width is set by the running effective gap also gives results nearly indistinguishable from the default ansatz. As a diagnostic, we also investigated the performance of the static MaxEnt closure with the best possible frequency ansatz at each flow step. That is, we set the frequency profile $\tilde P^{(2)}_\lambda (\Omega)$ in Eqs.~\eqref{eq:Lipkin_ME_G2lambda_replacement-a} and \eqref{eq:Lipkin_ME_G2lambda_replacement-b} to the exact normalized frequency dependence of $\tilde G^{(3)}_\lambda(\Omega,-\Omega,0)$ and $Q_{ab}\int_\omega e^{i\omega\eta}\tilde G^{(4)}_{\lambda,abcd}(\omega,-\omega,\Omega,-\Omega)$ obtained from diagonalization at each $\lambda$, while the amplitudes remain those reconstructed by the static MaxEnt closure. Although this moves the energy and several one- and two-point observables substantially closer to their exact values, it does not fully reproduce them. The remaining deviation reflects that the MaxEnt procedure reconstructs amplitudes of higher-order moments from the low-order moments in the least-biased way, but this least-biased guess need not match the physical statistical distribution.

Figure~\ref{Fig5-Lipkin} summarizes predictions from endpoints of the \emph{MaxEnt} FRG-DMFT flow for interacting theories with dimensionless interaction strength $0\leq\chi\leq1$. For $N=8$, $\chi_{j=N/2}=(7/8)\chi$, so the finite-$j$ mean-field critical condition $\chi_{j,c}=1$ corresponds to $\chi_c=8/7\simeq1.143$. The range shown therefore lies entirely within the normal-phase regime. In panel (a), the FRG-DMFT energy follows exact values for the ground-state energy substantially better than the undeformed mean-field branch. Accurate weak-coupling energies have also been obtained with other beyond-mean-field approaches, including the symmetry-projected coupled-cluster theory~\cite{2017-Wahlen-Strothman-JChemPhys.146.054110}, the in-medium similarity renormalization group (IMSRG)~\cite{2024-Stroberg-PhysRevC.110.044316}, and the generator-coordinate methods combined with eigenvector continuation (GCM/EC)~\cite{2024-Luo-PhysRevC.110.014309}. These results underscore that the energy is a useful but relatively permissive benchmark. Such approaches are usually assessed through energies and low-lying spectra and do not generally provide the quasi-spin density and its equal-time fluctuations as simultaneous outputs. Panels (b) and (c) provide a complementary one-body test, showing that FRG-DMFT preserves the parity constraints $s_x=s_y=0$ and reproduces the finite-$N$ bending of $s_z$ before the mean-field critical point.

\begin{figure*}[!t]
    \centering
    \includegraphics[width=0.96\textwidth]{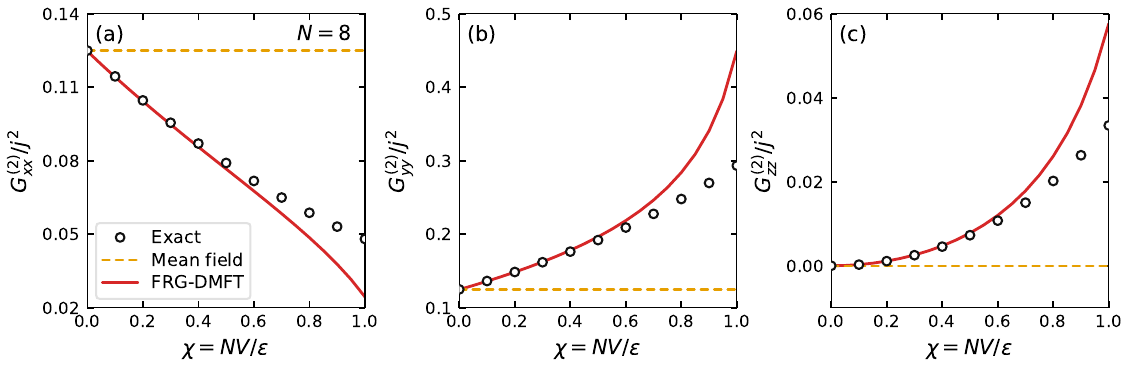}
    \caption{Normal-phase benchmark of the diagonal equal-time connected correlators $\Gtwo_{aa}(0,0^+)/j^2$ at $N=8$. Panels (a), (b), and (c) show the $xx$, $yy$, and $zz$ channels, respectively, as functions of the dimensionless interaction strength $\chi=NV/\varepsilon$. FRG-DMFT with the \emph{MaxEnt closure} and default $G^{(2)}_\lambda$ frequency profile (red solid line) is compared with exact diagonalization (black open circles) and mean-field calculations (orange dashed line).}
    \label{Fig6-Lipkin}
\end{figure*}

The fluctuation observables provide information beyond that contained in the ground-state energy and quasi-spin density. Figure~\ref{Fig6-Lipkin} presents the corresponding benchmark. At $\chi=0$, FRG-DMFT agrees with exact diagonalization by construction through the exact free initial condition. As $\chi$ increases, it follows the exact redistribution of fluctuation strength: the $xx$ channel decreases, the $yy$ channel increases, and the $zz$ channel is generated from zero. The mean-field branch leaves these connected fluctuations unchanged in the normal phase, whereas FRG-DMFT captures their interaction-induced evolution. The remaining discrepancies near $\chi\simeq1$ reflect the combined effects of the closure and frequency-profile approximations in Eq.~\eqref{eq:Lipkin_ME_G2lambda_replacement}. These results show why the quasi-spin density and equal-time covariances provide a stricter test of a density-matrix functional than the ground-state energy alone.

\begin{table*}[!t]
 \caption{Conceptual comparison between 1RDMFT and the present FRG-DMFT framework.}
 \label{tab:dmft_comparison}
 \centering
 \renewcommand{\arraystretch}{1.25}
 \begin{tabular*}{\textwidth}{@{\extracolsep{\fill}}lll}
  \toprule
  ~ & 1RDMFT & FRG-DMFT (This work) \\
  \midrule
  Primary variable & Full one-body reduced density matrix (1RDM) & Collective (degeneracy-summed) density matrix \\
  Energy determination & Variational minimization & RG-flow integration \\
  Main challenge & Interaction-energy functional and representability & Efficient and physically consistent closure\\
  Primary output & Ground-state (g.s.) energy and 1RDM & G.s. energy, one- and two-point correlators \\
  \bottomrule
 \end{tabular*}
\end{table*}

Table~\ref{tab:dmft_comparison} contrasts conventional 1RDMFT with the newly developed FRG-DMFT in terms of primary variable, energy determination, the main computational challenge, and the resulting physical outputs. Rather than approximating the interaction-energy functional directly and minimizing it over the $N$-representable 1RDM domain, FRG-DMFT constructs the functional through an effective-action flow from a solvable reference system. In the present vertex expansion, the effective action is expanded about the flowing stationary density, with its value determining the energy and its second functional derivative giving the inverse connected two-point correlator. The framework therefore provides the energy, density matrix, and frequency-dependent two-point correlations within the same flow, whereas in conventional 1RDMFT, two-body fluctuations are not determined by the minimizing 1RDM alone. Simultaneously benchmarking the energy, density, and equal-time fluctuations thus provides a more stringent test of predicted many-body correlations.

\section{Conclusions}
\label{sec:conclusion}

Progress on constructing density functionals from first principles has benefited greatly from appealing to renormalization group (RG) methods, and this work takes the first step towards extending these benefits to the broader reduced-density-matrix functional theory program. The formally exact infinite hierarchy of coupled RG flow equations guarantees physical representability if fully solved, and any observable computed from a finite subset of these flow equations can be systematically improved by including more information about higher-order correlations or their frequency dependence. We demonstrated that with an appropriate choice in approximation scheme, this new functional-renormalization-group density-matrix functional theory (FRG-DMFT) can efficiently predict observables in the normal phase of the exactly solvable Lipkin model. This formulation of the many-body problem shifts the challenge in one-body reduced-density-matrix functional theory from reliably approximating the interaction-energy functional and ensuring $N$-representability to determining an efficient and physically consistent truncation of an exact system of known coupled differential equations. 

By choosing the collective level-space density matrix (equivalently, the quasi-spin density $\bm s=\langle\hat{\bm J}\rangle$) as the basic variable in the coherent-state path integral formulation, we derived these coupled RG flow equations for the energy, quasi-spin density, and frequency-dependent two-density correlator. These RG equations start at a noninteracting reference system and evolve to the fully interacting theory, but must be truncated to solve in practice. We found that the approximation scheme giving the best overall agreement with the results of exact diagonalization was one that estimated the unknown higher-order density correlators in a way that is statistically consistent with lower-order correlators by appealing to a maximum-entropy principle. This work therefore demonstrates that the \emph{MaxEnt closure}, originally developed as an exact solution to a model with trivial spatial dependence~\cite{2026-WangSB-arXiv}, is a practical truncation scheme for more realistic many-body problems.

To evaluate the predictive accuracy and determine the physical consistency of the proposed FRG-DMFT approach, we identified how the physical $N$-representability constraints of the one-body reduced density matrix can be mapped onto generic FRG-DMFT problems. Since the Lipkin model is restricted to a fixed maximal quasi-spin sector, the expectation value of the quasi-spin algebra's quadratic Casimir operator is fixed, providing a much more stringent test of a truncation's quality. The \emph{MaxEnt closure} with a simple frequency ansatz satisfied this constraint much better than other candidate closures, reflecting a stronger physical consistency between the evolved density and fluctuations. 

Compared with mean-field theory, FRG-DMFT yields more accurate ground-state energies and longitudinal densities throughout the normal-phase interval and captures the interaction-induced redistribution of quasi-spin density fluctuations among all channels. The close agreement between predictions from a well-designed FRG-DMFT truncation and exact diagonalization underscores that determining more efficient and accurate physical truncation schemes for these hierarchical RG equations remains a pressing open problem.

Before applying this framework to realistic nuclear matter, an important next step is to benchmark these methods on other exactly solvable problems where the strongly coupled physics is known. Extending the FRG-DMFT to the strongly coupled deformed phase of the Lipkin model requires careful treatment due to the finite-size crossover and spontaneous symmetry breaking in the thermodynamic limit, which we plan to address in upcoming work~\cite{2026-WangSB-upcoming}. It would also be interesting to investigate whether a more sophisticated choice in initial conditions for the flow equations could further improve thermodynamic observables in the fully interacting theory (see, e.g., Refs.~\cite{PhysRevLett.112.196402, PhysRevB.91.045120, PhysRevB.99.104501, PhysRevB.99.115112}). Ultimately, this framework demonstrates that including information from the formally exact functional renormalization group flow can extend the density-matrix functional theory program to successfully model energies, densities, and fluctuations in a systematically improvable way.

\begin{acknowledgments}
We thank Tetsuo Hatsuda, Toru Murakami, Tomoya Naito, and Hiroyuki Tajima for stimulating discussions. S.W. acknowledges funding from the China Scholarship Council (CSC) (File No.~[202406050068]), the National Natural Science Foundation of China under grant No.~12575130, and the Chongqing Natural Science Foundation under grant No.~CSTB2025NSCQ-GPX0742. 
S.D. is grateful to the Mani L. Bhaumik Institute for Theoretical Physics for support.
H.L. acknowledges funding from the JSPS Grant-in-Aid under Grants Nos.~26K07063 and 26K01431. This project used Codex (OpenAI) for code development and implementation. The authors take sole responsibility for all writing and conclusions presented.
\end{acknowledgments}

\appendix

\begin{widetext}

\section{Detailed derivation of the flow equations with vertex expansion}
\label{app:flow_equation}

In this appendix, we derive the flow equations associated with the vertex expansion~\eqref{eq:Lipkin_vertex_expansion}. All vertices are evaluated at \(\bm s=\bar{\bm s}_\lambda\) unless stated otherwise. Explicitly, the first two vertices are
\begin{equation}\label{meq-0604-1}
    h_{\lambda,i}
    = \left.    \frac{\delta\Gamma_\lambda}{\delta s_i} \right|_{\bar{\bm s}_\lambda}, \qquad
        \Gamma^{(2)}_{\lambda,ij}
    = \left. \frac{\delta h_{\lambda,i}[\bm s]}{\delta s_j} \right|_{\bm s=\bar{\bm s}_\lambda}.
\end{equation}
The Legendre transform relates the two-point vertex to the inverse connected two-point correlator on the nonsingular response subspace,
\begin{equation}
    \Gamma^{(2)}_{\lambda,ij} = \left[\left(G^{(2)}_\lambda\right)^{-1}\right]_{ij}.
\end{equation}
Since $s_i = \delta W_\lambda/\delta h_i$, one has
\begin{equation}\label{meq-0518-2}
    \frac{\delta s_i}{\delta h_j} = \frac{\delta}{\delta h_j} \frac{\delta W_\lambda}{\delta h_i}=G^{(2)}_{\lambda,ij},
    \qquad
    \frac{\delta h_i}{\delta s_j} = \frac{\delta }{\delta s_j} \frac{\delta \Gamma_\lambda}{\delta s_i} 
    = \Gamma^{(2)}_{\lambda,ij} = \left[\left(G^{(2)}_\lambda\right)^{-1}\right]_{ij}.
\end{equation}
Therefore any source-generated object \(F[\bm h]\), when viewed as a functional of \(\bm s\) through the supremum source \(\bm h_\lambda^{\rm sup}[\bm s]\), satisfies
\begin{equation}\label{eq:Lipkin_chain_rule_s_h}
    \frac{\delta F}{\delta s_k}
    = \frac{\delta F}{\delta h_\ell} \frac{\delta h_\ell}{\delta s_k} 
    = \frac{\delta F}{\delta h_\ell} \Gamma^{(2)}_{\lambda,\ell k}.
\end{equation}
Applying Eq.~\eqref{eq:Lipkin_chain_rule_s_h} to \(F=G^{(2)}_{\lambda,ij}\) gives
\begin{equation}\label{eq:Lipkin_dG_ds}
    \frac{\delta G^{(2)}_{\lambda,ij}}{\delta s_k}
    = \frac{\delta G^{(2)}_{\lambda,ij}}{\delta h_\ell} \Gamma^{(2)}_{\lambda,\ell k}
    = G^{(3)}_{\lambda,ij\ell}\Gamma^{(2)}_{\lambda,\ell k}.
\end{equation}
The same chain rule of one order higher will be needed when the first-order source flow is differentiated once more. Applying Eq.~\eqref{eq:Lipkin_chain_rule_s_h} to \(F=G^{(3)}_{\lambda,ij\ell}\) gives
\begin{equation}\label{eq:Lipkin_dG3_ds}
    \frac{\delta G^{(3)}_{\lambda,ij\ell}}{\delta s_r}
    = \frac{\delta G^{(3)}_{\lambda,ij\ell}}{\delta h_m} \Gamma^{(2)}_{\lambda,mr}
    = G^{(4)}_{\lambda,ij\ell m}\Gamma^{(2)}_{\lambda,mr}.
\end{equation}
We will also need the density derivative of the two-point vertex. Differentiating \(\Gamma^{(2)}_{\lambda,i\ell}G^{(2)}_{\lambda,\ell j}=\delta_{ij}\) with respect to \(h_m\) gives
\begin{equation}
    \frac{\delta \Gamma^{(2)}_{\lambda,i\ell}}{\delta h_m}  G^{(2)}_{\lambda,\ell j}
        + \Gamma^{(2)}_{\lambda,i\ell}  G^{(3)}_{\lambda,\ell jm}
    = 0 .
\end{equation}
Multiplying by \( \Gamma^{(2)}_{\lambda,jn}\) on the right, and using $G^{(2)}_{\lambda,\ell j} \Gamma^{(2)}_{\lambda,jn} = \delta_{\ell n}$, one obtains
\begin{equation}
    \frac{\delta \Gamma^{(2)}_{\lambda,in}}{\delta h_m}
        + \Gamma^{(2)}_{\lambda,i\ell}  G^{(3)}_{\lambda,\ell jm} \Gamma^{(2)}_{\lambda,jn}
    = 0 .
\end{equation}
Next, multiplying by \( \Gamma^{(2)}_{\lambda,mr}\) on the right and then using Eq.~\eqref{eq:Lipkin_chain_rule_s_h} inversely (from right to left), one obtains
\begin{equation}\label{eq:Lipkin_dGamma2_ds}
    \frac{\delta \Gamma^{(2)}_{\lambda,in}}{\delta s_r}
    = -\Gamma^{(2)}_{\lambda,i\ell} G^{(3)}_{\lambda,\ell jm} \Gamma^{(2)}_{\lambda,jn} \Gamma^{(2)}_{\lambda,mr}.
\end{equation}
Equations~\eqref{eq:Lipkin_dG_ds}, \eqref{eq:Lipkin_dG3_ds}, and \eqref{eq:Lipkin_dGamma2_ds} are functional identities at fixed $\lambda$. They enter the total $\lambda$ derivatives along the physical trajectory~\eqref{eq-sbar}.

The physical effective action along the no-source trajectory is $\Gamma_\lambda[\bar{\bm s}_\lambda]$. Its total \(\lambda\) derivative reads
\begin{equation}
    \frac{d \Gamma_\lambda[\bar{\bm s}_\lambda] }{d\lambda}
    = \left. \frac{\partial \Gamma_\lambda[\bm s]}{\partial \lambda} \right|_{\bar{\bm s}_\lambda}
        + \left. \frac{\delta \Gamma_\lambda[\bm s]}{\delta s_i} \right|_{\bar{\bm s}_\lambda}
          \frac{d\bar s_{\lambda,i}}{d\lambda}
    = \left. \partial_\lambda\Gamma_\lambda[\bm s] \right|_{\bar{\bm s}_\lambda}
        + h_{\lambda,i}[\bar{\bm s}_\lambda] \frac{d\bar s_{\lambda,i}}{d\lambda}.
\end{equation}
The second term vanishes by the no-source condition \eqref{eq-sbar}.  Substituting the compact flow \eqref{eq:Lipkin_flow_compact} then gives
\begin{equation}\label{eq:Lipkin_G_flow_0}
    \frac{d \Gamma_\lambda[\bar{\bm s}_\lambda]}{d\lambda}
    = R_{ij}\left(  \bar s_{\lambda,i}\bar s_{\lambda,j} + G^{(2)}_{\lambda,ij} \right).
\end{equation}
In the zero-temperature limit, the flow of the ground-state energy is obtained as
\begin{equation}
    \frac{dE_\lambda}{d\lambda}
    = \lim_{\beta\to\infty} \frac{1}{\beta} R_{ij}  \left( \bar s_{\lambda,i}\bar s_{\lambda,j} + G^{(2)}_{\lambda,ij} \right),
\end{equation}
which is Eq.~\eqref{eq:flow_equaitons_coor-1}.

The one-point equation is obtained by differentiating the no-source condition
\eqref{eq-sbar} itself.  Taking a total \(\lambda\) derivative gives
\begin{equation}
    0 = \frac{d}{d\lambda} h_{\lambda,i}[\bar{\bm s}_\lambda]
      = \left. \partial_\lambda h_{\lambda,i}[\bm s] \right|_{\bar{\bm s}_\lambda} 
        + \left. \frac{\delta h_{\lambda,i}[\bm s]}{\delta s_\ell} \right|_{\bar{\bm s}_\lambda}
             \frac{d\bar s_{\lambda,\ell}}{d\lambda}
      = \left. \partial_\lambda h_{\lambda,i}[\bm s] \right|_{\bar{\bm s}_\lambda}
        + \Gamma^{(2)}_{\lambda,i\ell} \frac{d\bar s_{\lambda,\ell}}{d\lambda}.
\end{equation}
Multiplying $G^{(2)}_{\lambda,ki}$ from the left and using the inverse relation \eqref{eq:Lipkin_G2_inverse} leads to
\begin{equation}\label{eq:Lipkin_physical_density_flow}
    \frac{d\bar s_{\lambda,k}}{d\lambda}
    = - G^{(2)}_{\lambda,ki} \left. \partial_\lambda h_{\lambda,i}[\bm s] \right|_{\bar{\bm s}_\lambda}.
\end{equation}
It remains to evaluate the fixed-density derivative on the right-hand side. Differentiating Eq.~\eqref{eq:Lipkin_flow_compact} with respect to a general density component \(s_k\), before setting
\(\bm s=\bar{\bm s}_\lambda\), gives
\begin{equation}\label{meq-0604-2}
    \partial_\lambda h_{\lambda,k}[\bm s] = R_{ij} \frac{\delta}{\delta s_k} \left(s_i s_j+G^{(2)}_{\lambda,ij}\right).
\end{equation}
The derivative of \(s_i s_j\) gives \(2R_{kj}s_j\) with the symmetry \(R_{ij}=R_{ji}\), while the derivative of \(G^{(2)}_{\lambda,ij}\) is Eq.~\eqref{eq:Lipkin_dG_ds}. Therefore Eq.~\eqref{meq-0604-2} becomes 
\begin{equation}\label{eq:Lipkin_h_flow_general_s}
    \partial_\lambda h_{\lambda,k}[\bm s]
    = 2R_{kj}s_j + R_{ij}G^{(3)}_{\lambda,ij\ell} \Gamma^{(2)}_{\lambda,\ell k}.
\end{equation}
At the physical expansion point this becomes
\begin{equation}\label{eq:Lipkin_G_flow_1}
    \left. \partial_\lambda h_{\lambda,k}[\bm s] \right|_{\bar{\bm s}_\lambda}
    = 2R_{kj}\bar s_{\lambda,j} + R_{ij}G^{(3)}_{\lambda,ij\ell} \Gamma^{(2)}_{\lambda,\ell k}.
\end{equation}
Substituting Eq.~\eqref{eq:Lipkin_G_flow_1} into Eq.~\eqref{eq:Lipkin_physical_density_flow} and using that $G^{(2)}_\lambda$ and $\Gamma^{(2)}_\lambda$ are symmetric inverse matrices
\begin{equation}
    G^{(2)}_{\lambda,ki} \Gamma^{(2)}_{\lambda,\ell i}
    = G^{(2)}_{\lambda,ki} \Gamma^{(2)}_{\lambda, i \ell }
    = G^{(2)}_{\lambda,ik} \Gamma^{(2)}_{\lambda,\ell i}
    = \delta_{k\ell},
\end{equation}
we have the physical density flow
\begin{equation}\label{eq:Lipkin_physical_density_flow_explicit}
    \frac{d\bar s_{\lambda,k}}{d\lambda}
    = -2G^{(2)}_{\lambda,ki}R_{ij}\bar s_{\lambda,j} - R_{ij}G^{(3)}_{\lambda,ijk},
\end{equation}
which is Eq.~\eqref{eq:flow_equaitons_coor-2}.

The flow of the two-point correlator $G^{(2)}_{\lambda,mn} \equiv G^{(2)}_{\lambda,mn}[\bar{\bm s}_\lambda]$ is understood to be evaluated on the physical no-source trajectory:
\begin{equation}\label{eq:Lipkin_physical_G2_total_derivative}
    \frac{d G^{(2)}_{\lambda,mn}}{d\lambda}
    = \left. \partial_\lambda G^{(2)}_{\lambda,mn}[\bm s] \right|_{\bar{\bm s}_\lambda}
     + \left. \frac{\delta G^{(2)}_{\lambda,mn}[\bm{s}]}{\delta s_r} \right|_{\bar{\bm s}_\lambda}
        \frac{d\bar s_{\lambda,r}}{d\lambda}.
\end{equation}
The first term on the right-hand side follows from the partial derivative of $\Gamma^{(2)}_\lambda$. Differentiating $G^{(2)}_{\lambda,mk}\Gamma^{(2)}_{\lambda,kn}=\delta_{mn}$ at fixed density and multiplying by $G^{(2)}_\lambda$ gives
\begin{equation}\label{meq-0604-3}
    \left. \partial_\lambda G^{(2)}_{\lambda,mn} \right|_{\bm s}
    = -G^{(2)}_{\lambda,mk}
      \left. \partial_\lambda\Gamma^{(2)}_{\lambda,k\ell} \right|_{\bm s}
      G^{(2)}_{\lambda,\ell n}.
\end{equation}
The quantity $\partial_\lambda \Gamma^{(2)}_\lambda$ is obtained by differentiating Eq.~\eqref{eq:Lipkin_h_flow_general_s} once more with respect to the density. Using Eqs.~\eqref{eq:Lipkin_dG3_ds} and \eqref{eq:Lipkin_dGamma2_ds}, one finds
\begin{equation}\label{eq:Lipkin_Gamma2_flow}
    \partial_\lambda \Gamma^{(2)}_{\lambda,k\ell}
    = 2R_{k\ell}
      +R_{ij}G^{(4)}_{\lambda,iji_1 i_2 }
       \Gamma^{(2)}_{\lambda,i_1  k}\Gamma^{(2)}_{\lambda,i_2 \ell}
      -R_{ij}G^{(3)}_{\lambda,iji_1 }\Gamma^{(2)}_{\lambda,i_1 i_2 }
       G^{(3)}_{\lambda,i_2 i_3 i_4 }
       \Gamma^{(2)}_{\lambda,i_3  k}\Gamma^{(2)}_{\lambda,i_4 \ell}.
\end{equation}
Substituting Eq.~\eqref{eq:Lipkin_Gamma2_flow} into Eq.~\eqref{meq-0604-3} gives
\begin{align}\label{eq:Lipkin_G_flow_2}
    \left. \partial_\lambda G^{(2)}_{\lambda,mn} \right|_{\bm s}
    =  -2G^{(2)}_{\lambda,mk}R_{k\ell}G^{(2)}_{\lambda,\ell n}
        -R_{ij}G^{(4)}_{\lambda,ijmn} 
        +R_{ij}G^{(3)}_{\lambda,iji_1 }
        \Gamma^{(2)}_{\lambda,i_1 i_2 }G^{(3)}_{\lambda,i_2  mn}.
\end{align}
In obtaining the second and third terms, we used that $G^{(2)}_\lambda$ and $\Gamma^{(2)}_\lambda$ are symmetric inverse matrices. The second term in Eq.~\eqref{eq:Lipkin_physical_G2_total_derivative} follows from Eqs.~\eqref{eq:Lipkin_dG_ds} and \eqref{eq:Lipkin_physical_density_flow_explicit}:
\begin{align}\label{meq-0604-4}
    \frac{\delta G^{(2)}_{\lambda,mn}}{\delta s_r}
    \frac{d\bar s_{\lambda,r}}{d\lambda}
    =&\ G^{(3)}_{\lambda,mni_1 }\Gamma^{(2)}_{\lambda,i_1  r}
        \left[-2G^{(2)}_{\lambda,rk}R_{k\ell}\bar s_{\lambda,\ell}
              -R_{ij}G^{(3)}_{\lambda,ijr}\right] \nonumber\\
    =&\ -2G^{(3)}_{\lambda,mni_1 }\Gamma^{(2)}_{\lambda,i_1  r}
        G^{(2)}_{\lambda,rk}R_{k\ell}\bar s_{\lambda,\ell}
        -G^{(3)}_{\lambda,mni_1 }\Gamma^{(2)}_{\lambda,i_1  r}
        R_{ij}G^{(3)}_{\lambda,ijr}.
\end{align}
Combining Eqs.~\eqref{eq:Lipkin_G_flow_2} and \eqref{meq-0604-4} gives
\begin{align}\label{meq-0604-6}
    \frac{d G^{(2)}_{\lambda,mn}}{d\lambda}
    =&\ -2G^{(2)}_{\lambda,mk}R_{k\ell}G^{(2)}_{\lambda,\ell n}
        -R_{ij}G^{(4)}_{\lambda,ijmn}
        +R_{ij}G^{(3)}_{\lambda,iji_1 }
         \Gamma^{(2)}_{\lambda,i_1 i_2 }G^{(3)}_{\lambda,i_2  mn} \nonumber\\
     &\ -2G^{(3)}_{\lambda,mni_1 }\Gamma^{(2)}_{\lambda,i_1  r}
        G^{(2)}_{\lambda,rk}R_{k\ell}\bar s_{\lambda,\ell}
        -G^{(3)}_{\lambda,mni_1 }\Gamma^{(2)}_{\lambda,i_1  r}
         R_{ij}G^{(3)}_{\lambda,ijr}.
\end{align}
The third and fifth terms cancel after relabeling dummy indices and using the permutation symmetry of the connected correlators. Replacing the remaining two-point vertex by the inverse correlator then gives the physical two-point flow
\begin{equation}\label{eq:Lipkin_physical_G_flow_2}
    \frac{d G^{(2)}_{\lambda,mn}}{d\lambda}
    = -2G^{(2)}_{\lambda,mi}R_{ij}G^{(2)}_{\lambda,jn}
      -R_{ij}G^{(4)}_{\lambda,ijmn}
      -2G^{(3)}_{\lambda,mn\ell}
       \left[\left(G^{(2)}_\lambda\right)^{-1}\right]_{\ell r}
       G^{(2)}_{\lambda,ri}R_{ij}\bar s_{\lambda,j},
\end{equation}
which is Eq.~\eqref{eq:flow_equaitons_coor-3}.

\section{Detailed derivation of flow equations in frequency space}
\label{app:Matsubara}

We use the reduced Matsubara transform defined in Eq.~\eqref{eq:Lipkin_reduced_Matsubara_transform}. To make the origin of frequency conservation explicit, it is useful first to introduce the full finite-$\beta$ transform of an $n$-time correlator,
\begin{subequations}\label{eq:Lipkin_frequency_Gn_full_convention}
\begin{align}
    \tilde{\mathcal G}^{(n)}_{\lambda,a_1\cdots a_n}(\omega_1,\ldots,\omega_n)
    =&\ \int_0^\beta d\tau_1\cdots d\tau_n\, e^{i\sum_{r=1}^{n}\omega_r\tau_r}
            G^{(n)}_{\lambda,a_1\cdots a_n}(\tau_1,\ldots,\tau_n), \label{eq:Lipkin_frequency_Gn_full_forward}\\
    G^{(n)}_{\lambda,a_1\cdots a_n}(\tau_1,\ldots,\tau_n)
    =&\ \frac{1}{\beta^n}\sum_{\omega_1\cdots\omega_n} e^{-i\sum_{r=1}^{n}\omega_r\tau_r}
            \tilde{\mathcal G}^{(n)}_{\lambda,a_1\cdots a_n}(\omega_1,\ldots,\omega_n).
            \label{eq:Lipkin_frequency_Gn_full_backward}
\end{align}
\end{subequations}
If the correlator is invariant under a common imaginary-time shift, only $n-1$ relative times are independent. Choosing $\tau_n$ as the reference gives the reduced coefficient already defined in Eq.~\eqref{eq:Lipkin_reduced_Matsubara_forward}. The full transform in Eq.~\eqref{eq:Lipkin_frequency_Gn_full_forward} then becomes
\begin{align}\label{meq-0612-1}
    \tilde{\mathcal G}^{(n)}_{\lambda,a_1\cdots a_n}(\omega_1,\ldots,\omega_n)
    =&\ \int_0^\beta d\tau'_1\cdots d\tau'_n\, e^{i\sum_{r=1}^{n}\omega_r\tau'_r} 
        G^{(n)}_{\lambda,a_1\cdots a_n}(\tau'_1,\ldots,\tau'_n) \notag \\
    =&\ \int_0^\beta d\tau'_n \int_0^\beta du_1\cdots du_{n-1}\,
        e^{i\sum_{r=1}^{n-1}\omega_r(u_r+\tau'_n)}e^{i\omega_n\tau'_n}
        G^{(n)}_{\lambda,a_1\cdots a_n}(u_1+\tau'_n,\ldots,u_{n-1}+\tau'_n,\tau'_n) \notag \\
    =&\ \int_0^\beta d\tau'_n\,e^{i(\omega_1+\cdots+\omega_n)\tau'_n}
        \int_0^\beta du_1\cdots du_{n-1}\, e^{i\sum_{r=1}^{n-1}\omega_r u_r}
        G^{(n)}_{\lambda,a_1\cdots a_n}(u_1,\ldots,u_{n-1},0) \notag \\
    =&\ \beta\,\delta_{\omega_1+\cdots+\omega_n,0}\,
        \tilde G^{(n)}_{\lambda,a_1\cdots a_n}(\omega_1,\ldots,\omega_n).
\end{align}
Here $u_r=\tau'_r-\tau'_n$ is understood modulo $\beta$. Since the correlators are bosonic Matsubara correlators of collective spin operators, the relative-time integrations may be taken over one full period $0\le u_r<\beta$. This justifies the second equality in Eq.~\eqref{meq-0612-1}. Substituting Eq.~\eqref{meq-0612-1} into Eq.~\eqref{eq:Lipkin_frequency_Gn_full_backward} gives an equivalent frequency-conserving form of the inverse transform in Eq.~\eqref{eq:Lipkin_reduced_Matsubara_inverse},
\begin{equation}\label{eq:Lipkin_frequency_Gn_convention}
    G^{(n)}_{\lambda,a_1\cdots a_n}(\tau_1,\ldots,\tau_n)
    = \frac{1}{\beta^{n-1}} \sum_{\omega_1\cdots\omega_n} \delta_{\omega_1+\cdots+\omega_n,0}\, 
        e^{-i\sum_{r=1}^{n}\omega_r\tau_r} \tilde G^{(n)}_{\lambda,a_1\cdots a_n}(\omega_1,\ldots,\omega_n).
\end{equation}
For $n=2$, Eqs.~\eqref{eq:Lipkin_reduced_Matsubara_forward} and \eqref{eq:Lipkin_frequency_Gn_convention} reduce to
\begin{subequations}\label{eq:Lipkin_frequency_G2_convention}
\begin{align}
    \tilde G^{(2)}_{\lambda,ab}(\omega,-\omega)
    =&\ \int_0^\beta d\tau\, e^{i\omega\tau} G^{(2)}_{\lambda,ab}(\tau,0),\\
    G^{(2)}_{\lambda,ab}(\tau,\tau')
    =&\ \frac{1}{\beta}\sum_{\omega} e^{-i\omega(\tau-\tau')} \tilde G^{(2)}_{\lambda,ab}(\omega,-\omega). 
            \label{eq:Lipkin_frequency_to_time_G2}
\end{align}
\end{subequations}
Finally, in the zero-temperature limit, we have 
\begin{subequations}\label{eq:Lipkin_frequency_zeroT_convention}
\begin{align}
    G^{(2)}_{\lambda,ab}(\tau,\tau')
    &\xrightarrow{\beta\to\infty} \int_\omega e^{-i\omega(\tau-\tau')} \tilde G^{(2)}_{\lambda,ab}(\omega,-\omega),\\
    G^{(n)}_{\lambda,a_1\cdots a_n}(\tau_1,\ldots,\tau_n)
    &\xrightarrow{\beta\to\infty}
    \int_{\omega_1}\cdots\int_{\omega_{n-1}} e^{-i\sum_{r=1}^{n-1}\omega_r(\tau_r-\tau_n)} 
        \tilde G^{(n)}_{\lambda,a_1\cdots a_n} (\omega_1,\ldots,\omega_{n-1},-\omega_1-\cdots-\omega_{n-1}).
        \label{eq:Lipkin_frequency_to_time_Gn_zeroT}
\end{align}
\end{subequations}
In the following zero-temperature flow equations, we first derive the frequency-space ones at finite $\beta$ and then take the zero-temperature limit. The shorthand introduced in Eq.~\eqref{eq:T0limit} is used and the equal-time prescription inherited from Eq.~\eqref{eq:Lipkin_flow_G2} is kept as \(e^{i\omega\eta}\), with \(\eta=0^+\).

For the zeroth-order energy flow \eqref{eq:Lipkin_G_flow_0}, the disconnected term is trivial since $\bar{s}$ is imaginary-time independent:
\begin{equation}\label{eq:flowEqu_0-R1}
        R_{ij} \bar s_{\lambda,i} \bar s_{\lambda,j}
        = VQ_{ab} \int^\beta_0 d\tau \int^\beta_0 d\tau' \delta(\tau-\tau') \bar s_{\lambda,a}(\tau) \bar s_{\lambda,b}(\tau') 
        = VQ_{ab} \beta \bar s_{\lambda,a} \bar s_{\lambda,b}.
\end{equation}
The two-point correlator term can be expressed as the frequency sum
\begin{equation}\label{eq:flowEqu_0-R2}
    R_{ij} G^{(2)}_{\lambda,ij}
    = \int^\beta_0 d\tau VQ_{ab} G^{(2)}_{\lambda,ab}(\tau,\tau^+) 
    = \int^\beta_0 d\tau VQ_{ab} G^{(2)}_{\lambda,ab}(\tau,\tau + \eta)
    = VQ_{ab}\sum_\omega e^{i\omega\eta}\tilde G^{(2)}_{\lambda,ab}(\omega,-\omega).
\end{equation}
Substituting Eqs.~\eqref{eq:flowEqu_0-R1} and \eqref{eq:flowEqu_0-R2} into Eq.~\eqref{eq:Lipkin_G_flow_0}, dividing by $\beta$, and taking $\beta\to\infty$ gives Eq.~\eqref{eq:Lipkin_frequency_flow_0}.

For the first-order density flow \eqref{eq:Lipkin_physical_density_flow_explicit}, the term \(G^{(2)}R\bar s\) contains a static density leg. We write the external density index as $k=(c,\tau_k)$. Together with $i=(a,\tau_i)$, $j=(b,\tau_j)$, this term is
\begin{equation}\label{eq:flowEqu_1-R1}
    -2G^{(2)}_{\lambda,ki}R_{ij}\bar s_{\lambda,j}
    = -2VQ_{ab}\int_0^\beta d\tau\, \frac{1}{\beta}\sum_\omega e^{-i\omega(\tau_k-\tau)}
        \tilde G^{(2)}_{\lambda,ca}(\omega,-\omega)\bar s_{\lambda,b}
    = -2V \tilde G^{(2)}_{\lambda,ca}(0,0) Q_{ab}\bar s_{\lambda,b}.
\end{equation}
Here we used \(\int_0^\beta d\tau\,e^{i\omega\tau}=\beta\delta_{\omega,0}\), so only the zero-frequency response survives. For the three-point term $RG^{(3)}$ we start from the same composite-index rule,
\begin{align}\label{eq:flowEqu_1-R2}
    - R_{ij}G^{(3)}_{\lambda,ijk}
    &= - VQ_{ab}\int_0^\beta d\tau_i \int_0^\beta d\tau_j\, \delta(\tau_i-\tau_j) 
            G^{(3)}_{\lambda,abc}(\tau_i,\tau_j,\tau_k) \nonumber\\
    &= - VQ_{ab}\int_0^\beta d\tau\, G^{(3)}_{\lambda,abc}(\tau,\tau+\eta,\tau_k) \nonumber\\
    &= - VQ_{ab}\int_0^\beta d\tau\, \frac{1}{\beta^2} \sum_{\omega_1, \omega_2, \omega_3} \delta_{\omega_1+\omega_2+\omega_3,0}
        \, e^{-i\omega_1\tau -i\omega_2(\tau+\eta) -i\omega_3 \tau_k}
        \, \tilde G^{(3)}_{\lambda,abc}(\omega_1,\omega_2,\omega_3) \nonumber\\ 
    &= - VQ_{ab} \frac{1}{\beta^2} \sum_{\omega_1, \omega_2, \omega_3} \delta_{\omega_1+\omega_2+\omega_3,0}
        \beta \delta_{\omega_1+\omega_2,0} \, e^{-i\omega_2 \eta -i\omega_3 \tau_k}
        \, \tilde G^{(3)}_{\lambda,abc}(\omega_1,\omega_2,\omega_3) \nonumber\\ 
    &= - VQ_{ab} \frac{1}{\beta} \sum_{\omega_1} \, e^{i\omega_1 \eta -i0 \tau_k}
        \, \tilde G^{(3)}_{\lambda,abc}(\omega_1,-\omega_1,0) \nonumber\\ 
    &\xrightarrow{\beta\to\infty}\ - VQ_{ab}\int_\omega e^{i\omega\eta} \tilde G^{(3)}_{\lambda,abc}(\omega,-\omega,0).
\end{align}
The second line is the equal-time point-splitting prescription used already in the energy flow: the local interaction first gives $\tau_i=\tau_j$, and the coincident product is evaluated as $\tau_j=\tau_i+\eta$.  The third line inserts Eq.~\eqref{eq:Lipkin_frequency_Gn_convention}, and then the integral over $\tau$ enforces $\omega_1+\omega_2=0$ as shown in the fourth line.  Together with the time-translation constraint $\omega_1+\omega_2+\omega_3=0$, this gives $\omega_3=0$. The external factor is again $e^{-i0\tau_k}=1$, so the same external-time label drops out. Hence, combining Eqs.~\eqref{eq:flowEqu_1-R1} and \eqref{eq:flowEqu_1-R2} gives the flow equation of the density, i.e., Eq.~\eqref{eq:Lipkin_frequency_flow_1}.

For the second-order two-point correlator flow \eqref{eq:Lipkin_physical_G_flow_2}, we first restore the two external times explicitly. With spin labels $c,d$ and composite indices $m=(c,\tau_m)$, $n=(d,\tau_n)$, the left-hand side is
\begin{equation}\label{meq-0611-1}
    \frac{d}{d\lambda}G^{(2)}_{\lambda,cd}(\tau_m,\tau_n)
    = \frac{1}{\beta}\sum_\Omega e^{-i\Omega(\tau_m-\tau_n)}
    \frac{d}{d\lambda}\tilde G^{(2)}_{\lambda,cd}(\Omega,-\Omega).
\end{equation}
Here $\Omega$ is the external two-point frequency.  It should not be confused with the internal loop frequency $\omega$ that appears after the local interaction is contracted.  The time-domain equation is an equality for all $\tau_m-\tau_n$.  Therefore, after both sides are expanded as $(1/\beta)\sum_\Omega e^{-i\Omega(\tau_m-\tau_n)}(\cdots)$, the coefficients of each external Fourier mode must be equal.  In this sense the final two-point flow is an equation for an arbitrary fixed external frequency $\Omega$. For the first term on the right-hand side of Eq.~\eqref{eq:Lipkin_physical_G_flow_2}, the local interaction gives
\begin{align}
    -2G^{(2)}_{\lambda,mi}R_{ij}G^{(2)}_{\lambda,jn}
    =&\ -2VQ_{ab}\int_0^\beta d\tau\, G^{(2)}_{\lambda,ca}(\tau_m,\tau) G^{(2)}_{\lambda,bd}(\tau+\eta,\tau_n) \nonumber\\
    =&\ -2VQ_{ab}\int_0^\beta d\tau\, \frac{1}{\beta^2} \sum_{\Omega,\Omega'} 
        e^{-i\Omega(\tau_m-\tau)} e^{-i\Omega'(\tau+\eta-\tau_n)} 
        \tilde G^{(2)}_{\lambda,ca}(\Omega,-\Omega) \tilde G^{(2)}_{\lambda,bd}(\Omega',-\Omega') \nonumber\\
    =&\ -2VQ_{ab} \frac{1}{\beta^2}\sum_{\Omega,\Omega'} 
        e^{-i\Omega\tau_m} e^{-i\Omega'(\eta-\tau_n)} \beta \delta_{\Omega,\Omega'}
        \tilde G^{(2)}_{\lambda,ca}(\Omega,-\Omega) \tilde G^{(2)}_{\lambda,bd}(\Omega',-\Omega') \nonumber\\
    =&\ -2VQ_{ab} \frac{1}{\beta}\sum_{\Omega} e^{-i\Omega(\tau_m-\tau_n)}e^{-i\Omega\eta}
        \tilde G^{(2)}_{\lambda,ca}(\Omega,-\Omega) \tilde G^{(2)}_{\lambda,bd}(\Omega,-\Omega) \nonumber\\
    =&\ -2VQ_{ab} \frac{1}{\beta}\sum_{\Omega} e^{-i\Omega(\tau_m-\tau_n)} 
        \tilde G^{(2)}_{\lambda,ca}(\Omega,-\Omega) \tilde G^{(2)}_{\lambda,bd}(\Omega,-\Omega).
\end{align}
In the last line, the point-splitting factor \(e^{-i\Omega\eta}\) is attached to the external frequency only. After projecting the time-domain equation onto a fixed external Fourier mode,  \(\Omega\) is a parameter rather than a loop variable, so the point-splitting limit gives \(e^{-i\Omega\eta}\to 1\). By contrast, factors such as \(e^{i\omega\eta}\) multiplying internal frequency sums or integrals must be kept until the sum or integral is evaluated, because they encode the equal-time ordering prescription. Consequently, the coefficient of the external mode $e^{-i\Omega(\tau_m-\tau_n)}$ is
\begin{equation}\label{meq-0611-2}
    -2V \tilde G^{(2)}_{\lambda,ca}(\Omega,-\Omega) Q_{ab} \tilde G^{(2)}_{\lambda,bd}(\Omega,-\Omega).
\end{equation}
For the four-point term on the right-hand side of Eq.~\eqref{eq:Lipkin_physical_G_flow_2}, the two internal legs are again contracted by the local interaction and evaluated with the same point splitting:
\begin{align}
    R_{ij}G^{(4)}_{\lambda,ijmn}
    =&\ VQ_{ab}\int_0^\beta d\tau\, G^{(4)}_{\lambda,abcd} (\tau,\tau+\eta,\tau_m,\tau_n) \nonumber\\
    =&\ VQ_{ab}\int_0^\beta d\tau\, \frac{1}{\beta^3} \sum_{\omega_1\omega_2\omega_3\omega_4} 
        \delta_{\omega_1+\omega_2+\omega_3+\omega_4,0} 
        e^{-i\omega_1\tau} e^{-i\omega_2(\tau+\eta)} e^{-i\omega_3\tau_m} e^{-i\omega_4\tau_n}
        \tilde G^{(4)}_{\lambda,abcd} (\omega_1,\omega_2,\omega_3,\omega_4) \nonumber\\
    =&\ VQ_{ab} \frac{1}{\beta^3} \sum_{\omega_1\omega_2\omega_3\omega_4} 
        \delta_{\omega_1+\omega_2+\omega_3+\omega_4,0} \beta \delta_{\omega_1, -\omega_2}
        e^{-i\omega_2\eta} e^{-i\omega_3\tau_m} e^{-i\omega_4\tau_n}
        \tilde G^{(4)}_{\lambda,abcd} (\omega_1,\omega_2,\omega_3,\omega_4) \nonumber\\
    =&\ VQ_{ab} \frac{1}{\beta^2} \sum_{\omega_1\omega_3} 
        e^{i\omega_1\eta} e^{-i\omega_3(\tau_m-\tau_n)} 
        \tilde G^{(4)}_{\lambda,abcd} (\omega_1,-\omega_1,\omega_3,-\omega_3) \nonumber\\
    =&\ VQ_{ab} \frac{1}{\beta^2} \sum_{\omega,\Omega} 
        e^{i\omega\eta} e^{-i\Omega(\tau_m-\tau_n)} \tilde G^{(4)}_{\lambda,abcd} (\omega,-\omega,\Omega,-\Omega).
\end{align}
Thus, its finite-temperature contribution to the two-point flow is
\begin{equation}
    - R_{ij}G^{(4)}_{\lambda,ijmn}
    = - VQ_{ab} \frac{1}{\beta^2} \sum_{\omega,\Omega} 
        e^{i\omega\eta} e^{-i\Omega(\tau_m-\tau_n)} \tilde G^{(4)}_{\lambda,abcd} (\omega,-\omega,\Omega,-\Omega).
\end{equation}
Extracting the coefficient of the external Fourier mode and then taking $\beta\to\infty$ gives
\begin{equation}\label{meq-0611-3}
    - VQ_{ab} \int_\omega e^{i\omega\eta} \tilde G^{(4)}_{\lambda,abcd} (\omega,-\omega,\Omega,-\Omega).
\end{equation}
The remaining third term on the right-hand side of Eq.~\eqref{eq:Lipkin_physical_G_flow_2} can be written as
\begin{equation} \label{meq-0611-third-term-start}
    T_{\lambda,cd}(\tau_m,\tau_n)
    \equiv -2 \int_0^\beta d\tau_a\int_0^\beta d\tau_r\, G^{(3)}_{\lambda,cda}(\tau_m,\tau_n,\tau_a)
        \left[\left(G^{(2)}_\lambda\right)^{-1}\right]_{ae}(\tau_a,\tau_r) B_{\lambda,e}(\tau_r),
\end{equation}
with $B_{\lambda,e}(\tau_r) \equiv G^{(2)}_{\lambda,ri}R_{ij}\bar s_{\lambda,j}$, where $r=(e,\tau_r)$. Using Eq.~\eqref{eq:flowEqu_1-R1} for this static leg gives
\begin{align} \label{meq-0611-static-leg-zero}
    B_{\lambda,e}(\tau_r) = V \tilde G^{(2)}_{\lambda,ef}(0,0)Q_{fb}\bar s_{\lambda,b}.
\end{align}
Thus $B_{\lambda,e}(\tau_r)$ carries only the zero-frequency component. Acting with the inverse two-point function gives
\begin{equation} \label{meq-0611-inverse-static-leg}
    \begin{split}
    A_{\lambda,a}(\tau_a)
    \equiv&\ \int_0^\beta d\tau_r\, \left[\left(G^{(2)}_\lambda\right)^{-1}\right]_{ae}(\tau_a,\tau_r) B_{\lambda,e}(\tau_r) \\
    =&\ VQ_{fb}\bar s_{\lambda,b} \int_0^\beta d\tau_r\, \frac{1}{\beta}\sum_\nu e^{-i\nu(\tau_a-\tau_r)}
        \left[\tilde G^{(2)}_\lambda(\nu,-\nu)\right]^{-1}_{ae} \tilde G^{(2)}_{\lambda,ef}(0,0) \\
    =&\ VQ_{fb}\bar s_{\lambda,b} \frac{1}{\beta}\sum_\nu e^{-i\nu\tau_a} \beta\delta_{\nu,0}
            \left[\tilde G^{(2)}_\lambda(\nu,-\nu)\right]^{-1}_{ae} \tilde G^{(2)}_{\lambda,ef}(0,0) \\
    =&\ V \left[\tilde G^{(2)}_\lambda(0,0)\right]^{-1}_{ae} \tilde G^{(2)}_{\lambda,ef}(0,0) Q_{fb}\bar s_{\lambda,b} \\
    =&\ VQ_{ab}\bar s_{\lambda,b}.
    \end{split}
\end{equation}
Substituting Eq.~\eqref{meq-0611-inverse-static-leg} into Eq.~\eqref{meq-0611-third-term-start}, the remaining step is the external two-point projection of the three-point function:
\begin{equation} \label{meq-0611-third-term-frequency}
    \begin{split}
    T_{\lambda,cd}(\tau_m,\tau_n)
    =&\ -2VQ_{ab}\bar s_{\lambda,b} \int_0^\beta d\tau_a\, G^{(3)}_{\lambda,cda}(\tau_m,\tau_n,\tau_a) \\
    =&\ -2VQ_{ab}\bar s_{\lambda,b} \int_0^\beta d\tau_a\, \frac{1}{\beta^2} \sum_{\omega_1,\omega_2,\omega_3} 
        \delta_{\omega_1+\omega_2+\omega_3,0} e^{-i\omega_1\tau_m} e^{-i\omega_2\tau_n} e^{-i\omega_3\tau_a} 
            \tilde G^{(3)}_{\lambda,cda}(\omega_1,\omega_2,\omega_3) \\
    =&\ -2VQ_{ab}\bar s_{\lambda,b} \frac{1}{\beta} \sum_{\omega_1,\omega_2,\omega_3} \delta_{\omega_1+\omega_2+\omega_3,0} 
        \delta_{\omega_3,0} e^{-i\omega_1\tau_m} e^{-i\omega_2\tau_n} 
            \tilde G^{(3)}_{\lambda,cda}(\omega_1,\omega_2,\omega_3) \\
    =&\ -2VQ_{ab}\bar s_{\lambda,b} \frac{1}{\beta} \sum_{\omega_1} 
         e^{-i\omega_1(\tau_m-\tau_n)}  \tilde G^{(3)}_{\lambda,cda}(\omega_1,-\omega_1,0) \\
    =&\ -2VQ_{ab}\bar s_{\lambda,b} \frac{1}{\beta} \sum_{\Omega} e^{-i\Omega(\tau_m-\tau_n)} 
        \tilde G^{(3)}_{\lambda,cda}(\Omega,-\Omega,0) \\
    =&\ \frac{1}{\beta}\sum_{\Omega} e^{-i\Omega(\tau_m-\tau_n)} 
        \left[ -2V \tilde G^{(3)}_{\lambda,cda}(\Omega,-\Omega,0) Q_{ab}\bar s_{\lambda,b} \right].
    \end{split}
\end{equation}
Therefore the coefficient of the external mode $e^{-i\Omega(\tau_m-\tau_n)}$ is
\begin{equation}\label{meq-0611-4}
    -2V \tilde G^{(3)}_{\lambda,cda}(\Omega,-\Omega,0) Q_{ab}\bar s_{\lambda,b}.
\end{equation}
Combining Eqs.~\eqref{meq-0611-1}--\eqref{meq-0611-4} and taking the zero-temperature limit gives the two-point flow equation~\eqref{eq:Lipkin_frequency_flow_2}.

\section{Free initial conditions}
\label{app:IniCon}

At $\lambda=0$, the ground state of the reference Hamiltonian $\hat H_0=\varepsilon\hat J_z$ in the fixed-$j$ sector is $|\Omega_0\rangle=|j,-j\rangle$, with $\varepsilon>0$. Therefore the initial energy and one-point density are
\begin{equation}\label{eq:Lipkin_initial_E_s_zeroT}
    E_{\lambda=0}=-\varepsilon j,\qquad \bar{\bm s}_{\lambda=0}=(0,0,-j).
\end{equation}

For the frozen closure, the required contracted free kernels can be evaluated directly at zero temperature. With $Q=\operatorname{diag}(1,-1,0)$, the free three-point contraction vanishes,
\begin{equation}
    Q_{ab}\int_\omega e^{i\omega\eta}\tilde G^{(3)}_{0,abc}(\omega,-\omega,0)=0,
\end{equation}
whereas the contracted four-point kernel is
\begin{equation}\label{eq:Lipkin_initial_G4_analytic}
    K^{(4)}_{0,cd}(\Omega)
    \equiv Q_{ab}\int_\omega e^{i\omega\eta}
    \tilde G^{(4)}_{0,abcd}(\omega,-\omega,\Omega,-\Omega)
    =-\frac{jQ_{cd}}{\varepsilon^2+\Omega^2}.
\end{equation}
The external-frequency three-point slices needed in the two-point flow are obtained analogously by differentiating the free two-point response with respect to a static source. These analytic expressions are used in the production frozen calculation and avoid an auxiliary finite-temperature or imaginary-time discretization.

The zero-temperature two-point correlator of the free reference is transformed to frequency space as
\begin{equation}\label{meq-0611-5}
    \tilde G^{(2)}_{0,ab}(\omega,-\omega)
    = \int_{-\infty}^{\infty}d\tau\,e^{i\omega\tau} G^{(2)}_{0,ab}(\tau,0).
\end{equation}
The corresponding imaginary-time correlator is
\begin{equation}\label{eq:Lipkin_initial_G2_zeroT_def}
    G^{(2)}_{0,ab}(\tau,\tau')
    = \langle \Omega_0|\mathcal{T}_\tau \hat J_a(\tau)\hat J_b(\tau')|\Omega_0\rangle -\bar s_{0,a}\bar s_{0,b},
\end{equation}
where the expectation value is taken in the free ground state and $\hat J_a(\tau)$ is the imaginary-time Heisenberg operator,
\begin{equation}
    \hat J_a(\tau) = e^{\tau\hat H_0}\hat J_a e^{-\tau\hat H_0}.
\end{equation}
The imaginary-time evolution matrix element in Eq.~\eqref{eq:Lipkin_initial_G2_zeroT_def} with $\tau'=0$ can be calculated by inserting a complete set of eigenstates of $\hat H_0$. The final expression of the two-point correlator in Matsubara-frequency space is written as
\begin{equation}\label{eq:Lipkin_initial_G2_zeroT_matrix}
    \tilde G^{(2)}_{0,ab}(\omega,-\omega)
    =
    \frac{j}{\varepsilon^2+\omega^2}
    \begin{pmatrix}
        \varepsilon & \omega & 0\\
        -\omega & \varepsilon & 0\\
        0 & 0 & 0
    \end{pmatrix}_{ab}, \qquad a,b =x,y,z.
\end{equation}

For the analytic derivation of higher-order free correlators, we start from the finite-$\beta$ spectral representation and take $\beta\to\infty$ after the imaginary-time integrations. For an $n$-point moment, the finite-$\beta$ trace is
\begin{equation}\label{eq:Lipkin_finite_beta_moment_def}
    M^{(n)}_{0,\beta;a_1\cdots a_n}(\tau_1,\ldots,\tau_n)
    = \frac{1}{Z_0(\beta)} \Tr_j \left[ e^{-\beta\hat H_0} \mathcal{T}_\tau \hat J_{a_1}(\tau_1)\cdots \hat J_{a_n}(\tau_n) \right], 
    \qquad Z_0(\beta)=\Tr_j e^{-\beta\hat H_0}.
\end{equation}
This trace keeps the full imaginary-time circle before the limit $\beta\to\infty$ is taken. Take one time ordering
\begin{equation}
    \tau_{\pi_1}>\tau_{\pi_2}>\cdots>\tau_{\pi_n},
\end{equation}
as an example, where $\pi$ is a permutation of $(1,\ldots,n)$. Inserting complete sets of eigenstates of $\hat H_0$ gives
\begin{subequations}
    \begin{align}
        M^{(n)}_{0,\beta;a_1\cdots a_n}(\tau_1,\ldots,\tau_n)\big|_{\pi}
    =&\ \frac{1}{Z_0(\beta)} \sum_{\alpha_0} 
        \langle \alpha_0 | e^{-\beta\hat H_0} 
            \hat J_{a_{\pi_1}}(\tau_{\pi_1})\cdots \hat J_{a_{\pi_n}}(\tau_{\pi_n}) | \alpha_0\rangle \label{meq-0613-1}\\
    =&\ \frac{1}{Z_0(\beta)} \sum_{\alpha_0, \alpha_1, \cdots, \alpha_{n-1}} e^{-\beta E_{\alpha_0}} 
        \langle \alpha_0 | \hat J_{a_{\pi_1}}(\tau_{\pi_1}) |\alpha_1\rangle \langle \alpha_1| 
        \cdots |\alpha_{n-1}\rangle \langle \alpha_{n-1}| \hat J_{a_{\pi_n}}(\tau_{\pi_n}) | \alpha_0\rangle.
    \end{align}
\end{subequations}
The matrix element inside is calculated as
\begin{equation}
        \langle \alpha_{r-1} | \hat J_{a_{\pi_r}}(\tau_{\pi_r}) |\alpha_r\rangle
        = \langle \alpha_{r-1} | e^{\tau_{\pi_r}\hat{H}_0} \hat J_{a_{\pi_r}} e^{-\tau_{\pi_r}\hat{H}_0} |\alpha_r\rangle  
        = e^{\tau_{\pi_r} (E_{\alpha_{r-1}}-E_{\alpha_r})} \langle \alpha_{r-1} | \hat J_{a_{\pi_r}} |\alpha_r\rangle.
\end{equation}
Therefore with $\alpha_n\equiv\alpha_0$, the finite-$\beta$ trace can be expressed as
\begin{equation}\label{eq:Lipkin_initial_Mn_spectral}
\begin{split}
    M^{(n)}_{0,\beta;a_1\cdots a_n}(\tau_1,\ldots,\tau_n)\big|_{\pi}
    =&\ \frac{1}{Z_0(\beta)} \sum_{\alpha_0,\ldots,\alpha_{n-1}} e^{-\beta E_{\alpha_0}} 
        \prod_{r=1}^{n} \left[ e^{\tau_{\pi_r}(E_{\alpha_{r-1}}-E_{\alpha_r})} 
        \langle \alpha_{r-1}|\hat J_{a_{\pi_r}}|\alpha_r\rangle \right].
\end{split}
\end{equation}
All states in the sums are states in the fixed-$j$ space. Thus the calculation is finite-dimensional and is reduced to matrix elements of $\hat J_x$, $\hat J_y$, and $\hat J_z$. From the full moment $M^{(n)}$, its connected part $G^{(n)}$ can be obtained by the standard cumulant subtraction. Afterwards, the frequency-space correlator is obtained with the reduced transform in Eq.~\eqref{eq:Lipkin_reduced_Matsubara_forward}: the last time is used as the reference time and is fixed to zero,
\begin{equation}\label{eq:Lipkin_initial_Gn_frequency_def}
    \tilde G^{(n)}_{0,a_1\cdots a_n} (\omega_1,\ldots,\omega_{n-1},-\sum_{r=1}^{n-1}\omega_r )
    = \lim_{\beta\to\infty} \int_0^\beta d\tau_1\cdots d\tau_{n-1}\, e^{i\sum_{r=1}^{n-1}\omega_r\tau_r} 
        G^{(n)}_{0,\beta;a_1\cdots a_n}(\tau_1,\ldots,\tau_{n-1},0).
\end{equation}

For $G^{(3)}_0$ and $G^{(4)}_0$, we only need to construct the frequency slices and contracted kernels that enter the flow equations. On the right-hand side of the one-point flow equation \eqref{eq:Lipkin_frequency_flow_1}, the free three-point input enters only through the contracted slice
\begin{equation}\label{eq:Lipkin_initial_G3_Q_contraction}
    K^{(3)}_{0,c}
    \equiv Q_{ab}\lim_{\eta\to0^+}\int_{-\infty}^{\infty}\frac{d\omega}{2\pi}\,
    e^{i\omega\eta}\tilde G^{(3)}_{0,abc}(\omega,-\omega,0)
    = \lim_{\beta\to\infty} Q_{ab}\frac{1}{\beta}\sum_\omega 
            e^{i\omega\eta} \tilde G^{(3)}_{0,abc}(\omega,-\omega,0).
\end{equation}
The point-splitting factor belongs to the internal frequency sum/integral. It should therefore be kept in the definition of the contracted object.
With the reduced transform convention, this frequency slice is
\begin{equation}\label{eq:Lipkin_initial_G3_slices}
    \tilde G^{(3)}_{0,abc}(\omega,-\omega,0)
    = \lim_{\beta\to\infty} \int_0^\beta d\tau_1d\tau_2\, e^{i\omega(\tau_1-\tau_2)} G^{(3)}_{0,\beta;abc}(\tau_1, \tau_2,0).
\end{equation}
The three-point term in the two-point flow \eqref{eq:Lipkin_frequency_flow_2} has the same frequency ordering, namely
$\tilde G^{(3)}_{\lambda,cda}(\Omega,-\Omega,0)$. Inserting Eq.~\eqref{eq:Lipkin_initial_G3_slices} into Eq.~\eqref{eq:Lipkin_initial_G3_Q_contraction} gives
\begin{equation}\label{meq-0602-5}
    K^{(3)}_{0,c}
    = \lim_{\beta\to\infty} Q_{ab} \int_0^\beta d\tau_1d\tau_2\, \frac{1}{\beta}\sum_\omega 
            e^{i\omega(\tau_1-\tau_2+\eta)} G^{(3)}_{0,\beta;abc}(\tau_1,\tau_2,0).  
\end{equation}
For the free reference state, $K^{(3)}_{0,c}=0$. Consequently, the frozen one-point flow has no higher-cumulant source term and, since $Q_{ab}\bar s_{\lambda,b}=0$, preserves $\bar{\bm s}=(0,0,-j)$. With this static density, the initially vanishing longitudinal row and column of $\tilde G^{(2)}_0$ and $K^{(4)}_{0,zc}=K^{(4)}_{0,cz}=0$ from Eq.~\eqref{eq:Lipkin_initial_G4_analytic} ensure that the frozen two-point flow also preserves $\tilde G^{(2)}_{\lambda,zc}=\tilde G^{(2)}_{\lambda,cz}=0$, so no longitudinal fluctuation is generated.

The four-point term on the right-hand side of the second-order flow, Eq.~\eqref{eq:Lipkin_frequency_flow_2}, needs the slice
\begin{equation}\label{eq:Lipkin_initial_G4_slice}
    \tilde G^{(4)}_{0,abcd}(\omega,-\omega,\Omega,-\Omega)
    = \lim_{\beta\to\infty}\int_0^\beta d\tau_a\,d\tau_b\,d\tau_c\,
        e^{i\omega(\tau_a-\tau_b)+i\Omega\tau_c} G^{(4)}_{0,\beta;abcd}(\tau_a,\tau_b,\tau_c,0).
\end{equation}
Here $Q_{ab}$ is the same interaction matrix in the flow equation, $Q=\mathrm{diag}(1,-1,0)$. After contraction with $Q_{ab}$ and summation over the internal frequency, the four-point input can be written as
\begin{equation}\label{eq:Lipkin_initial_G4_kernel_def}
    K^{(4)}_{0,cd}(\Omega)
    \equiv Q_{ab}\lim_{\beta\to\infty}\frac{1}{\beta}\sum_\omega e^{i\omega\eta}
        \tilde G^{(4)}_{0,abcd}(\omega,-\omega,\Omega,-\Omega),
\end{equation}
where $\eta=0^+$ is kept until the equal-time ordering is fixed. Inserting Eq.~\eqref{eq:Lipkin_initial_G4_slice} gives
\begin{equation}
    K^{(4)}_{0,cd}(\Omega) = Q_{ab}\lim_{\beta\to\infty}
    \int_0^\beta d\tau_a\,d\tau_b\,d\tau_c\, e^{i\Omega\tau_c} G^{(4)}_{0,\beta;abcd}(\tau_a,\tau_b,\tau_c,0)
    \frac{1}{\beta}\sum_{\omega} e^{i\omega(\tau_a-\tau_b+\eta)} .
\end{equation}
The Matsubara sum enforces $\tau_b=\tau_a+\eta$ modulo $\beta$, implementing the equal-time contraction of the two internal legs. Evaluating the remaining integrals and taking the zero-temperature limit yields the analytic kernel in Eq.~\eqref{eq:Lipkin_initial_G4_analytic}.

\end{widetext}

%

\end{document}